%% file: main.tex
\documentclass[11pt]{article}

\usepackage[letterpaper,margin=1in]{geometry}
\usepackage[T1]{fontenc}
\usepackage[sc]{mathpazo}
\usepackage{microtype}

\usepackage{amsmath,amssymb,amsthm}
\usepackage{booktabs}
\usepackage[section]{placeins}

\usepackage[dvipsnames]{xcolor}
\usepackage{tikz}
\usetikzlibrary{arrows.meta,calc,decorations.pathreplacing}

\colorlet{reflink}{Magenta!78!black}
\colorlet{citelink}{RoyalBlue!75!black}
\usepackage[
  colorlinks,
  linkcolor=reflink,
  citecolor=citelink,
  urlcolor=citelink,
  hyperfootnotes=false
]{hyperref}
\usepackage[nameinlink]{cleveref}

\newtheorem{theorem}{Theorem}[section]
\newtheorem{lemma}[theorem]{Lemma}

\theoremstyle{definition}
\newtheorem{definition}[theorem]{Definition}
\theoremstyle{plain}

\newcommand{\dist}{\operatorname{dist}}
\newcommand{\cut}{\operatorname{cut}}

\colorlet{keyog}{BurntOrange!72!black}
\newcommand{\key}[1]{\textcolor{keyog}{#1}}

\newcommand{\hkfont}{\fontsize{9}{11}\selectfont}
\newcommand{\hkfn}{\fontsize{8}{9.5}\selectfont}

\def\sI{5.5pt}
\def\sR{6pt}
\def\sQ{8pt}
\def\sD{9pt}
\def\sM{12pt}

\colorlet{ink}{black}
\colorlet{bl}{RoyalBlue!65!gray}
\colorlet{og}{BurntOrange!70!gray}
\colorlet{bluetint}{RoyalBlue!15}
\colorlet{orangetint}{BurntOrange!22}

\tikzset{
  hk/.style={line cap=round,line join=round,font=\hkfont,every node/.style={text=ink}},
  ot/.style={text=ink},
  bt/.style={text=ink},
  fn/.style={font=\hkfn},
  hd/.style={text=ink,font=\hkfont\bfseries},
}

\tikzset{
  rail/.style={draw=ink,draw opacity=.6,line width=.8pt},
  axis/.style={draw=bl,draw opacity=.65,line width=.9pt},
  site/.style={circle,fill=bl,inner sep=0pt,minimum size=#1},
  hktip/.style={-{Stealth[length=6pt,width=5pt]}},
  mv/.style={draw=og,line width=1.4pt,hktip},
  new/.style={draw=og,line width=1.6pt},
  cut/.style={draw=og,line width=1pt,dash pattern=on 3pt off 3pt},
  guide/.style={draw=bl,draw opacity=.45,line width=.7pt,dash pattern=on 2.5pt off 2.5pt},
  br/.style={
    draw=bl,draw opacity=.75,line width=.8pt,
    decorate,decoration={brace,amplitude=4pt,#1}
  },
  br/.default={},
}

\tikzset{
  cellbox/.style={draw=bl,fill=bl!14,line width=.8pt,rounded corners=1.5pt},
  cellshut/.style={draw=og,fill=og!30,line width=.9pt,rounded corners=1.5pt},
  cellnext/.style={
    draw=og,fill=bl!14,line width=1pt,
    dash pattern=on 2.5pt off 1.5pt,rounded corners=1.5pt
  },
}

\title{A Hegselmann--Krause Chain with Cubic Freezing Time}
\author{
  Qilin Ye\\
  Stanford University\\
  \texttt{yql@stanford.edu}
  \and
  Ashish Goel\\
  Stanford University\\
  \texttt{ashishg@stanford.edu}
}
\date{}

\begin{document}

\maketitle

\begin{abstract}
In the one-dimensional Hegselmann--Krause model, agents sit on the real line, and in each round, every agent moves to the average location of all agents within distance $1$ of it. Sooner or later, no agent moves anymore, and we say that the system freezes. It is known that a system of $n$ agents freezes within $O(n^3)$ rounds, and that some systems of $n$ agents take $\Omega(n^2)$ rounds to freeze. We close this gap by exhibiting a \emph{simple} starting configuration of $n$ agents that takes $\Omega(n^3)$ rounds to freeze.
\end{abstract}


\input{sections/introduction}
\input{sections/tensions}
\input{sections/cell}
\input{sections/cycle}
\input{sections/construction}
\input{sections/proof}

\bibliographystyle{alpha}
\begingroup
\hypersetup{urlcolor=reflink}
\bibliography{refs}
\endgroup

\appendix
\crefalias{section}{appendix}
\input{sections/appendix-one-cycle}
\input{sections/appendix-geometry}

\end{document}

%% file: sections/introduction.tex
\section{Introduction}\label{sec:intro}

From their very inception, the fields of social choice and network analysis have been concerned with how individuals' opinions evolve in response to the opinions of others around them~\cite{Buc54,Fre56}. These opinion dynamics are key to understanding phenomena such as consensus and polarization~\cite{DG74,ILLMW19,LRL79,BGM13,DGM14,DGL13,Cha12}, and also to designing network interactions~\cite{FGMS17,FSDB21} that can lead to productive deliberation and societal decision making. The simplest and the most studied model of opinion dynamics is the DeGroot model~\cite{DG74}, where each individual adopts a convex combination (a weighted average) of the opinions of itself and its neighbors.

In the original DeGroot model~\cite{DG74}, the weights in this convex combination are fixed, so the pairs with positive weight define a \emph{static} network~\cite{BKO15}. In contrast, the Hegselmann--Krause (HK) model~\cite{HK02}, which is the object of study in this paper, combines the averaging behavior of the DeGroot model with a \emph{dynamic} notion of local neighborhoods. Even a small change in an agent's opinion can change its neighborhood, and hence the averaging rule that governs its subsequent motion. The HK model is similar in spirit to Schelling's models of network behavior, where a node's neighbors are defined based on the current physical location of the node~\cite{Sch71}.

In the one-dimensional HK model, we consider a set of $n$ agents that sit on the real line, and time runs in rounds $0, 1, 2, \dots$. We say two agents \emph{see each other} when they are within distance $1$, and in each round, every agent moves simultaneously to the average location of all agents that it sees, including itself. That is, if $x_i(t)$ is the location of agent $i$ at round $t$, then
\[
  x_i(t+1)=\frac{1}{\lvert N_i(t)\rvert}\sum_{j\in N_i(t)}x_j(t),
  \qquad\text{where } N_i(t)=\{j : \lvert x_j(t)-x_i(t)\rvert\le1\}.
\]


Observe that agents at a common location see the same agents, so they move to the same location, and they stay together from then on. Therefore, it is convenient to merge them into a single agent\footnote{This also applies to agents that come to a common location later on. From then on, we count them as one agent, whose mass is the sum of their masses.} and we call the number of agents merged into it its \emph{mass}. And when we count agents, we count each one with its mass. We say the system \emph{freezes} when no agent moves anymore.

It is known that every system of $n$ agents freezes within $O(n^3)$ rounds, as shown by Bhattacharyya, Braverman, Chazelle and Nguyen~\cite{BBCN13} and independently by Mohajer and Touri~\cite{MT13}. On the other hand, Wedin and Hegarty~\cite{WH15} constructed a system of $n$ agents that takes $\Omega(n^2)$ rounds to freeze, which is the best lower bound known so far.

Our main result closes this gap by raising the lower bound to $\Omega(n^3)$. Throughout our analysis, to keep track of who sees whom in each round, it is convenient to define an \emph{interaction graph} on the set of agents (merged and weighted by mass), with an edge between every two agents that see each other. 

\begin{theorem}\label{thm:main}
There is a starting configuration of $n$ agents that takes $\Omega(n^3)$ rounds to freeze. Moreover, the interaction graph of this configuration at round $0$ is a chain.\footnote{In other words, every agent sees only its immediate neighbors on the left and on the right (if there are any).}
\end{theorem}

Our chain is symmetric across a midpoint, and its left half roughly looks like the following:

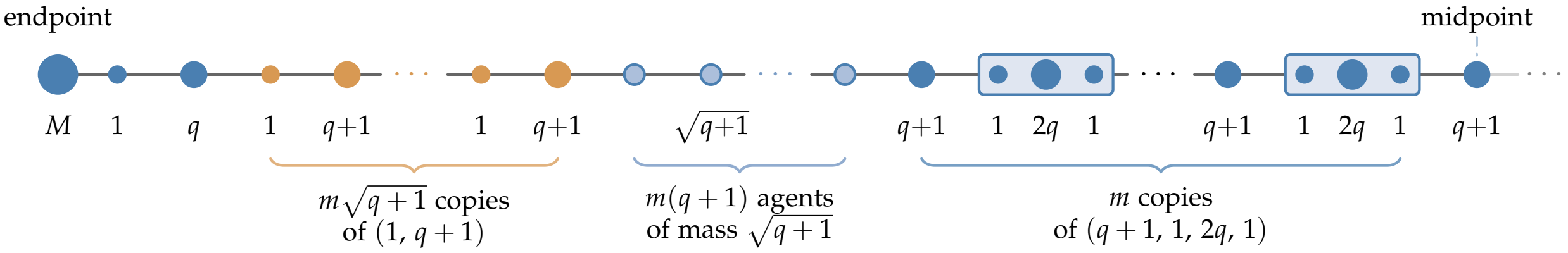
\begin{figure}[ht]
\centering
\makebox[\textwidth][c]{\input{figures/chain-overview}}
\caption{The left half of our chain, with the mass of each agent written below it. The right half is its mirror image. Here, $q$ is a large constant, and $m$ is the number of cells in each half.}
\label{fig:chain-overview}
\end{figure}

Our construction borrows an idea from the ``dumbbell'' construction of~\cite{WH15}. As in their example, we make each endpoint heavy and place it very close to its only neighbor, so that it creeps in very slowly.

On a high level, the motion of our chain is driven by its \emph{cells}, highlighted in blue. Each cell consists of three agents, such that the two on the outside start a little more than $1$ apart, so they do not see each other initially. But once they do, they pull each other in, and so the cell suddenly shrinks by a large amount. Since the midpoint stays put by symmetry and the heavy endpoint barely moves, the rest of the half-chain has to stretch to take up the room. The idea is that before the next cell can collapse, the endpoint has to creep in by about as much as the cell has shrunk. In our construction, on each side of the midpoint, the cells collapse in this way one after another, and each time, it takes $\Theta(n^2)$ rounds until the next cell collapses. We put $\Theta(n)$ cells on each side, and ensure that the chain does not freeze until the last cell has collapsed. Therefore, overall the system takes $\Omega(n^3)$ rounds to freeze.

While we assume in this paper that all agents have identical behavior, heterogeneous generalizations of the HK model have also received considerable attention~\cite{Lor10,MB12}. When agents have different confidence radii, the system need not even converge, as recently shown by Etesami and Touri~\cite{ET26}.

Another natural generalization is to allow opinions to be points in $\mathbb{R}^d$~\cite{BBCN13}, where it is known that freezing time admits a dimension-free upper bound of $O(n^4)$~\cite{Mar16}. Our lower bound immediately carries over to this setting, since agents that start on a line stay on that line. We conjecture that our $\Omega(n^3)$ lower bound is in fact tight in multiple dimensions.

\vspace{5pt}

\paragraph{AI Disclosure.}
The initial construction for our cubic lower bound is due to GPT-6.2 Astra. For completeness, a condensed version of its output can be found \href{https://yql-skorpion.github.io/source/public/Stanford/AI_gen_notes/HK_cubic_lower_bound/proof.pdf}{here}.

In writing this paper, we wanted to explain how one might arrive at such a construction in the first place. In Astra's original construction, a single buffer with carefully chosen parameters does all the heavy lifting at once, and unfortunately we found it particularly difficult to motivate the design of this buffer. Consequently, a substantial part of our work went into understanding the different roles that the buffer plays, figuring out how to separate them into two buffers while preserving the cubic lower bound, and developing an exposition in which each of the choices we make in building the chain is well motivated.

We also used Claude Opus 5.5 to fine-tune the figures and to polish the prose. We take full responsibility for the final manuscript and for the correctness of the proofs.

%% file: figures/chain-overview.tex
\begin{tikzpicture}[hk]
\colorlet{lb}{bl!40}
\def\y{2.60}\def\ym{1.98}
\draw[rail] (0.50,\y)--(3.87,\y) (4.57,\y)--(7.67,\y) (8.37,\y)--(11.67,\y) (12.37,\y)--(15.32,\y);
\draw[rail,draw opacity=.18] (15.32,\y)--(15.75,\y);
\draw[guide] (15.32,2.99)--(15.32,2.80);
\draw[cellbox] (10.12,2.39) rectangle (11.52,2.81);
\draw[cellbox] (13.32,2.39) rectangle (14.72,2.81);
\node[site=\sM] at (0.50,\y){};
\node[site=\sI] at (1.12,\y){};
\node[site=\sQ] at (1.92,\y){};
\node[fn,anchor=base] at (0.50,\ym){$M$};
\node[fn,anchor=base] at (1.12,\ym){$1$};
\node[fn,anchor=base] at (1.92,\ym){$q$};
\foreach \x in {2.72,4.92}{
  \node[site=\sI,fill=og] at (\x,\y){}; \node[site=\sQ,fill=og] at (\x+.80,\y){};
  \node[fn,anchor=base] at (\x,\ym){$1$}; \node[fn,anchor=base] at (\x+.80,\ym){$q{+}1$};}
\node[text=og] at (4.22,\y){$\cdots$};
\foreach \x in {6.52,7.32,8.72} \node[site=\sR,fill=lb,draw=bl,line width=.8pt] at (\x,\y){};
\node[text=bl!70] at (8.02,\y){$\cdots$};
\node[fn,anchor=base] at (7.32,\ym){$\sqrt{q{+}1}$};
\foreach \x in {9.52,12.72}{
  \node[site=\sQ] at (\x,\y){};
  \node[site=\sI] at (\x+.80,\y){}; \node[site=\sD] at (\x+1.30,\y){}; \node[site=\sI] at (\x+1.80,\y){};
  \node[fn,anchor=base] at (\x,\ym){$q{+}1$};
  \node[fn,anchor=base] at (\x+.80,\ym){$1$}; \node[fn,anchor=base] at (\x+1.30,\ym){$2q$}; \node[fn,anchor=base] at (\x+1.80,\ym){$1$};}
\node at (12.02,\y){$\cdots$};
\node[site=\sQ] at (15.32,\y){};
\node[fn,anchor=base] at (15.32,\ym){$q{+}1$};
\node[opacity=.5] at (16.05,\y){$\cdots$};
\node[fn] at (0.50,3.18){endpoint};
\node[fn] at (15.32,3.18){midpoint};
\draw[br=mirror,draw=og] (2.72,1.72)--(5.72,1.72);
\node[fn,align=center] at (4.22,1.12){$m\sqrt{q+1}$ copies\\of $(1,\,q+1)$};
\draw[br=mirror,draw=bl!55,draw opacity=1] (6.52,1.72)--(8.72,1.72);
\node[fn,align=center] at (7.62,1.12){$m(q+1)$ agents\\of mass $\sqrt{q+1}$};
\draw[br=mirror] (9.52,1.72)--(14.52,1.72);
\node[fn,align=center] at (12.02,1.12){$m$ copies\\of $(q+1,\,1,\,2q,\,1)$};
\end{tikzpicture}

%% file: sections/tensions.tex
\section{Tensions \textit{\&} cells}\label{sec:tensions}

In this section, we define two notions that come in handy: (i) tensions, which give the HK rule an intuitive physical interpretation, and allow us to rewrite it in a form that we can follow along a chain, and (ii) cells, the building blocks of our construction.

\subsection{The HK rule in terms of tensions}\label{sec:hk-tensions}

Think of the chain as a system of springs, in which every two agents that see each other are connected by a spring that pulls them together. Then, naturally, an agent would move toward the side from which it is pulled harder. 

Since we look at one round at a time, we drop the round from our notation. We number the agents $0,1,2,\dots$ from left to right,\footnote{Since the agents never overtake each other, this numbering stays valid in every round.} and we write $x_i$ for agent $i$'s location, $\mu_i$ for its mass, and $\dist(i,j)=\lvert x_i-x_j\rvert$ for the distance between agents $i$ and $j$.

To know which way an agent moves, we want to compare how hard the chain is pulled together on its two sides. So, for every two neighbors $i$ and $i+1$, we define the \emph{cut} $\cut(i,i+1)$ that partitions the agents into $0, \dots, i$ and $i+1$ onwards. Every edge of the interaction graph that connects the two parts crosses this cut and pulls them together. To measure how hard the two parts are pulled together in a way that turns the averaging of the HK rule into a simple difference, we let each edge between agents $j$ and $k$ contribute $\mu_j\mu_k\dist(j,k)$.

\begin{definition}[Tension]\label{def:tension}
Given $\cut(i,i+1)$, we define its \emph{tension} to be the sum of $\mu_j\mu_k\dist(j,k)$ over the edges between agents $j$ and $k$ that cross the cut, i.e.,
\[
  F_i=\sum_{\substack{j\le i<k\\ j,\,k\text{ see each other}}}\mu_j\mu_k\dist(j,k).
\]
\end{definition}

On a chain, only the edge between agents $i$ and $i+1$ crosses $\cut(i,i+1)$, which gives $F_i=\mu_i\mu_{i+1}\dist(i,i+1)$. For the lemma below to cover the two ends as well, we also define a cut to the left of the first agent and one to the right of the last agent. No edge crosses them, so their tensions are $0$, and we write $F_{-1}=0$ for the first.

Let us first write the HK rule in our notation: by definition, $j$ moves to the right by
\[
  s_j=\frac{1}{\sigma_j}\sum_{k\text{ sees }j}\mu_k(x_k-x_j),
\]
where $\sigma_j$ is the total mass that $j$ sees, including itself. To relate this with the tensions, which add up terms of the form $\mu_j\mu_k\dist(j,k)$, we multiply by $\mu_j\sigma_j$, split the sum by the side on which $k$ lies, and obtain
\[
  \mu_j\sigma_js_j=\sum_{\substack{k>j\\ k\text{ sees }j}}\mu_j\mu_k\dist(j,k)-\sum_{\substack{k<j\\ k\text{ sees }j}}\mu_j\mu_k\dist(j,k).
\]
Indeed, the right side is just the difference of the tensions on the two sides of $j$.

\begin{lemma}\label{lem:tension}
For every agent $j$, we have $F_j-F_{j-1}=\mu_j\sigma_js_j$.
\end{lemma}

\begin{proof}
Look at $F_j-F_{j-1}$. An edge with one endpoint to the left of $j$ and the other to the right of $j$ crosses both $\cut(j-1,j)$ and $\cut(j,j+1)$, so it appears in both $F_j$ and $F_{j-1}$ and cancels. An edge with both endpoints on the same side of $j$ crosses neither of these two cuts. What remains are the edges with one endpoint at $j$. Those whose other endpoint lies to the right of $j$ appear in $F_j$, and those whose other endpoint lies to the left of $j$ appear in $F_{j-1}$. So, $F_j-F_{j-1}$ equals the RHS.
\end{proof}

By \Cref{lem:tension}, an agent steps toward the side with the larger tension, and it stands still exactly when the tensions on its two sides are equal. Two immediate consequences:
\begin{itemize}
\item The first and the last agent each step inward whenever they see another agent, since the cut to the left of the first agent and the one to the right of the last agent have tension $0$.
\item The system freezes exactly when no two agents see each other.\footnote{This is possible since many agents merge along the way. The agents that remain when the system freezes are all more than $1$ apart.} Indeed, if no agent moves, then $F_j=F_{j-1}$ for every $j$. Every tension is then equal to $F_{-1}=0$, so no edge crosses any cut.
\end{itemize}

%% file: sections/cell.tex
\subsection{Cells}\label{sec:cell}

\begin{definition}[Cell]\label{def:cell}
We define a \emph{cell} as three consecutive agents $c$, $c+1$ and $c+2$ with masses $1$, $2q$ and $1$, such that $c+1$ sees $c$ and $c+2$. We call $\dist(c,c+2)$ its \emph{span}, and $\cut(c,c+1)$ and $\cut(c+1,c+2)$, on the two sides of $c+1$, its two \emph{cuts}. We say that the cell \emph{settles} in the first round in which its span becomes at most $1$, so that $c$ and $c+2$ start seeing each other. We call the cell \emph{unsettled} before this round and \emph{settled} from then on.
\end{definition}

In our construction, every cell starts unsettled with a span a little more than $1$. Throughout this section, the cell sits inside a chain. Every agent sees only its immediate neighbors, apart from the edge that connects $c$ and $c+2$ when the cell settles.

Recall that a system may only freeze when no two agents (at different locations) see each other. Before a cell settles, its middle agent sees the other two by definition, so \key{the system cannot freeze as long as some cell is unsettled}. Therefore, we want to control when each cell settles, i.e., when its span comes down to $1$. We relate the span to the tensions via the following lemma:

\begin{lemma}\label{lem:span}
While a cell is unsettled, $F_c+F_{c+1}=2q\dist(c,c+2)$.
\end{lemma}

\begin{proof}
While the cell is unsettled, the only edge that crosses $\cut(c,c+1)$ is the one between $c$ and $c+1$, and the only edge that crosses $\cut(c+1,c+2)$ is the one between $c+1$ and $c+2$. So, $F_c=2q\dist(c,c+1)$ and $F_{c+1}=2q\dist(c+1,c+2)$.
\end{proof}

Thus, if we do not count the new edge yet, the cell settles when $F_c+F_{c+1}$ first comes down to $2q$ or below. In our construction, the middle agent stays almost exactly halfway, so this happens when both of its tensions come down to $q$. Later, we build our chain so that the tensions stay close to $q$ throughout. Consequently, here we choose mass $2q$ for the middle agent so that every unsettled cell is close to settling, and a small change of the tensions decides when it settles.

%% file: sections/cycle.tex
\section{Overview of one cycle}\label{sec:cycle}

Our construction makes the chain symmetric about a \emph{midpoint} agent. By symmetry, the midpoint never moves and cells at mirror locations settle in the same round. For our analysis, we therefore only follow the left half of the chain from now on, and we call its left end, agent $0$, the \emph{endpoint}. In our construction, the cells of this half-chain settle one at a time, with cells closer to the endpoint first. In this section, we provide a walkthrough of what happens when a cell settles, and we defer the technical details to \Cref{sec:proof}.

At a high level, the half-chain goes through one cycle for each cell. When a cell settles, it sets off a series of events that wiggle the tensions and move the agents around. {In our construction, precisely when everything has calmed down, the tensions of the next cell toward the midpoint have come down just enough for it to settle, and a new cycle begins.}

Throughout, everything is determined by the tensions, so let us see what the tensions look like just before a cycle begins. Our ``invariant'' is that \key{every time a cycle is about to begin, all tensions are approximately $q$}. Indeed, as everything has calmed down by then, the agents barely move, so by \Cref{lem:tension}, the tensions are nearly equal along the half-chain. Moreover, by \Cref{lem:span}, the two tensions of the cell that is about to settle add up to just above $2q$, so both of them are close to $q$.

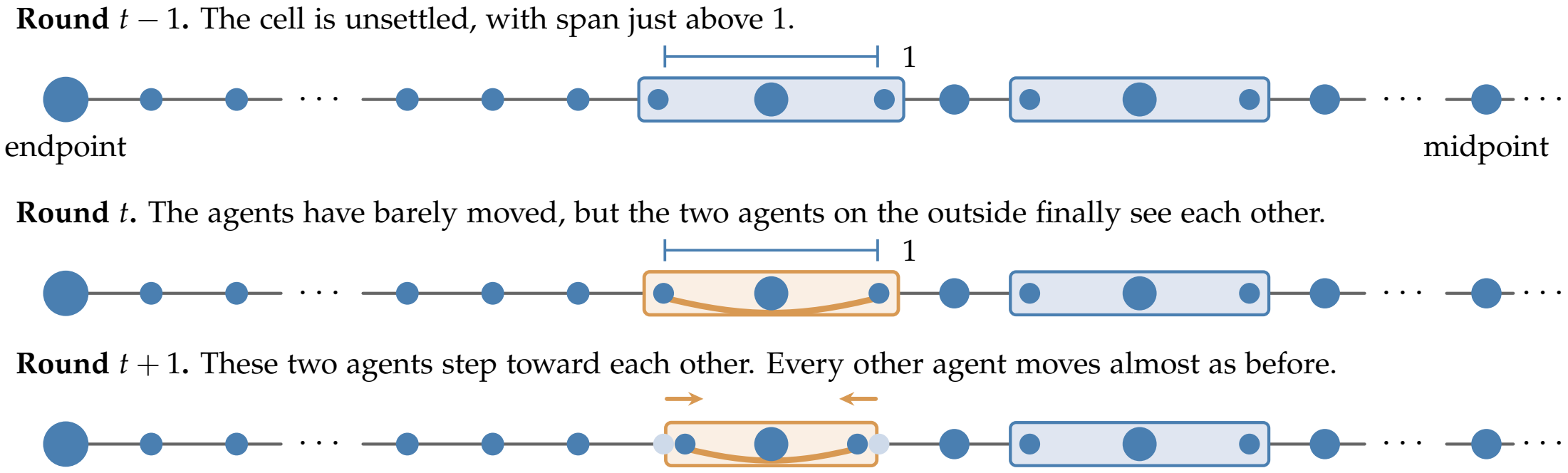
\begin{figure}[ht]
\centering
\makebox[\textwidth][c]{\input{figures/settle-rounds}}
\caption{A cell settling, round by round, with the motion exaggerated. Most of its shrinking happens in round $t+1$. Continued in \Cref{fig:room-spreads}.}
\label{fig:settle-rounds}
\end{figure}

We now walk through one cycle. Fix a cell, and suppose that it settles at round $t$. At this round, the agents stand almost where they stood a round earlier because things have calmed down. The only difference is that the two agents $c$ and $c+2$ on the outside of the cell now see each other. In round $t+1$, each of them includes the other in its average and therefore steps toward the other a lot. The middle agent is pulled equally from both sides and stays put. All other agents see the same agents at almost the same places as before, so they barely move. It follows that most of the shrinking of the cell happens in this one round, as \Cref{fig:settle-rounds} shows.

By the end of the cycle, just before the next cell settles, the two tensions of our cell are close to $q$ again, like all the others. To find out how much the cell has shrunk by then, we read its span off them as in \Cref{lem:span}, now with the new edge between $c$ and $c+2$ included.

\begin{lemma}\label{lem:room}
Once a cell has settled, $F_c+F_{c+1}=(2q+2)\dist(c,c+2)$.
\end{lemma}

\begin{proof}
Each of the two cuts is now crossed by an edge to the middle agent and by the edge between $c$ and $c+2$, whose length is the span. So,
\[
  F_c+F_{c+1}=2q\bigl(\dist(c,c+1)+\dist(c+1,c+2)\bigr)+2\dist(c,c+2)=(2q+2)\dist(c,c+2). \qedhere
\]
\end{proof}

\begin{figure}[ht]
\centering
\makebox[\textwidth][c]{\input{figures/cell-settles}}
\caption{A cell just before, at and after it settles. The new edge raises both tensions from $q$ to $q+1$, and they are back at $q$ once the cell has shrunk by $\frac{1}{q+1}$, the room that it frees (shaded).}
\label{fig:cell-settles}
\end{figure}
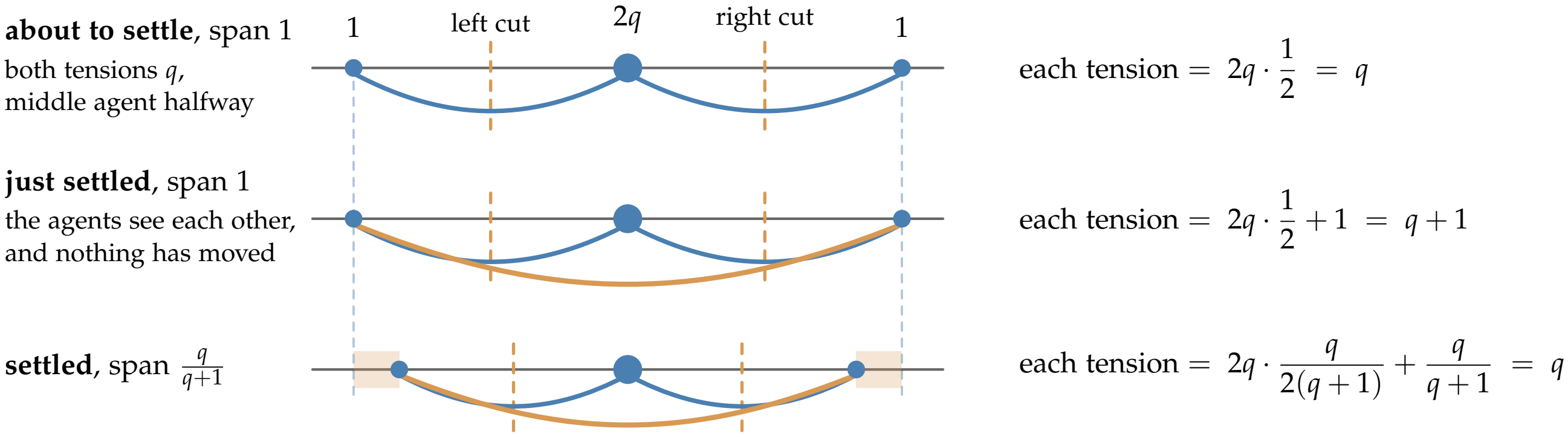

Therefore, by the end of the cycle, the cell has span $\frac{2q}{2q+2}=\frac{q}{q+1}$, which is $\frac{1}{q+1}$ less than when it settled. We call this length the \emph{room} that the cell frees (see \Cref{fig:cell-settles}). But where does this free room go?

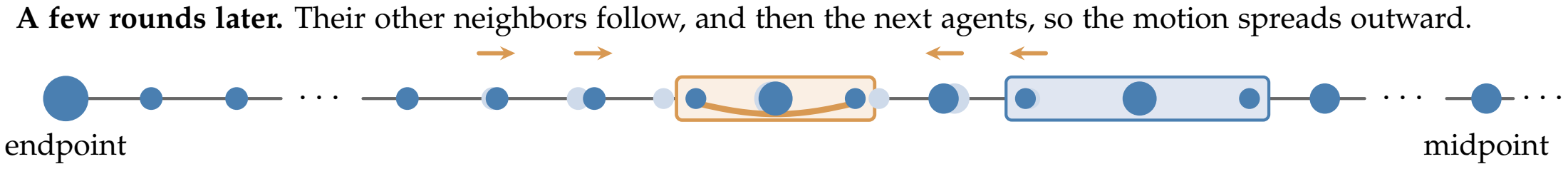
\begin{figure}[ht]
\centering
\makebox[\textwidth][c]{\input{figures/room-spreads}}
\caption{The half-chain of \Cref{fig:settle-rounds}, a few rounds later. The motion spreads outward.}
\label{fig:room-spreads}
\end{figure}

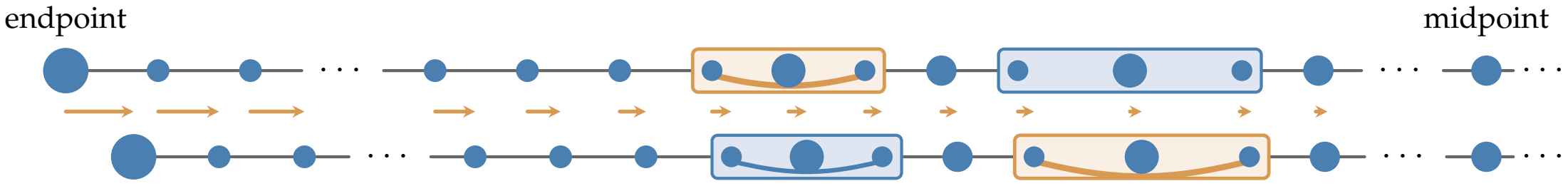
\begin{figure}[ht]
\centering
\makebox[\textwidth][c]{\input{figures/endpoint-moves-in}}
\caption{The half-chain once the motion dies down, and after the endpoint has moved in.}
\label{fig:endpoint-moves-in}
\end{figure}

The other agents take up this room. As a result, the rest of the half-chain is stretched out a bit, like a stretched spring, and all the tensions rise by about the same small amount. Indeed, the two ends of the half-chain hardly move while this happens. The midpoint never moves, and we make the endpoint heavy, so that it moves in only slowly. So, the half-chain keeps almost all of its length, but the settled cell now needs $\frac{1}{q+1}$ less of it. The other agents therefore have to spread out, which raises the tensions, but only by a small amount, since many agents share the room. \Cref{fig:room-spreads} shows how they do so. From round $t+2$ on, the motion spreads outward. It first reaches the other neighbors of $c$ and $c+2$, then the next agents, and so on. Once the motion dies down, the agents barely move again, so the tensions are nearly equal again (see the top of \Cref{fig:endpoint-moves-in}).

The higher tensions keep the next cell from settling because its two tensions are now a little above $q$. The half-chain keeps this extra tension until it has shortened by $\frac{1}{q+1}$, the room that the settled cell freed. Since the midpoint never moves, \key{only the endpoint can shorten the half-chain}.

Recall the endpoint is heavy, so this process is slow. More precisely, we give the endpoint mass $M$ and agent $1$ mass $1$, and we build our chain so that the endpoint sees only agent $1$. By our ``invariant'', $F_0$ is approximately $q$ when the cycle begins, and as we just saw, the settled cell raises it only by a small amount. So, we have $\dist(0,1)=F_0/M\approx\frac{q}{M}$ in every round of the cycle, and the endpoint steps $\frac{\dist(0,1)}{M+1}\approx s$ to the right in each of these rounds, whether or not a cell has just settled, where $s=\frac{q}{M(M+1)}$. To move in by $\frac{1}{q+1}$, it therefore needs about $\tau$ rounds, where
\[
  \tau=\frac{1/(q+1)}{s}=\frac{M(M+1)}{q(q+1)}.
\]

Meanwhile, the rest of the half-chain follows the endpoint in, and all the tensions slowly fall together. Think of our stretched spring again, where one end (at the chain's midpoint) is held still, and suppose we slowly move its other end (the left half-chain's endpoint) in. Since we move it slowly, the spring stays evenly stretched while it shortens. Likewise, the agents between the two ends take only tiny steps, and the tensions on their two sides stay nearly equal. The agents near the endpoint move in with it, the cells barely move, and the agents in between move a little closer together (see \Cref{fig:endpoint-moves-in}). Once the endpoint has moved in by $\frac{1}{q+1}$, the tension everywhere is back near $q$, and the next cycle begins.

We take $M=\Theta(n)$, and we place $\Theta(n)$ cells in each half-chain. Then each cycle takes about $\tau=\Theta(n^2)$ rounds, and all the cycles together take $\Theta(n^3)$ rounds.

However, two things could break this cycle. First, several cells might settle together. Second, as the endpoint moves in, it might start seeing a second agent and consequently speed up. To prevent both, we place more agents, which we call the \emph{buffer}, between the endpoint and the cells, which we describe next.

%% file: figures/settle-rounds.tex
\begin{tikzpicture}[hk]
\node[fn,anchor=west] at (0,4.27){\textbf{Round $t-1$.} The cell is unsettled, with span just above $1$.};
\draw[rail] (0.600,3.55)--(2.599,3.55) (3.359,3.55)--(12.660,3.55) (13.420,3.55)--(14.040,3.55);
\node[bt] at (13.040,3.55){$\cdots$};
\node[bt] at (2.979,3.55){$\cdots$};
\node[bt] at (14.340,3.55){$\cdots$};
\draw[cellbox] (5.920,3.35) rectangle (8.380,3.75);
\draw[cellbox] (9.370,3.35) rectangle (11.770,3.75);
\node[site=\sM] at (0.600,3.55){};
\node[site=\sR] at (1.393,3.55){};
\node[site=\sR] at (2.186,3.55){};
\node[site=\sR] at (3.771,3.55){};
\node[site=\sR] at (4.564,3.55){};
\node[site=\sR] at (5.357,3.55){};
\node[site=\sI] at (6.100,3.55){}; \node[site=\sD] at (7.150,3.55){}; \node[site=\sI] at (8.200,3.55){};
\node[site=\sI] at (9.550,3.55){}; \node[site=\sD] at (10.570,3.55){}; \node[site=\sI] at (11.590,3.55){};
\node[site=\sQ] at (8.850,3.55){};
\node[site=\sQ] at (12.290,3.55){};
\node[site=\sQ] at (13.790,3.55){};
\draw[bl,line width=.7pt,|-|] (6.150,3.95)--(8.150,3.95); \node[bt,fn,anchor=west] at (8.230,3.95){$1$};
\node[fn] at (0.600,3.09){endpoint};
\node[fn] at (13.790,3.09){midpoint};
\node[fn,anchor=west] at (0,2.47){\textbf{Round $t$.} The agents have barely moved, but the two agents on the outside finally see each other.};
\draw[rail] (0.600,1.75)--(2.599,1.75) (3.359,1.75)--(12.660,1.75) (13.420,1.75)--(14.040,1.75);
\node[bt] at (13.040,1.75){$\cdots$};
\node[bt] at (2.979,1.75){$\cdots$};
\node[bt] at (14.340,1.75){$\cdots$};
\draw[cellshut,fill=og!12] (5.970,1.55) rectangle (8.330,1.95);
\draw[cellbox] (9.370,1.55) rectangle (11.770,1.95);
\draw[new] (6.150,1.71) to[bend right=14] (8.150,1.71);
\node[site=\sM] at (0.600,1.75){};
\node[site=\sR] at (1.393,1.75){};
\node[site=\sR] at (2.186,1.75){};
\node[site=\sR] at (3.771,1.75){};
\node[site=\sR] at (4.564,1.75){};
\node[site=\sR] at (5.357,1.75){};
\node[site=\sI] at (6.150,1.75){}; \node[site=\sD] at (7.150,1.75){}; \node[site=\sI] at (8.150,1.75){};
\node[site=\sI] at (9.550,1.75){}; \node[site=\sD] at (10.570,1.75){}; \node[site=\sI] at (11.590,1.75){};
\node[site=\sQ] at (8.850,1.75){};
\node[site=\sQ] at (12.290,1.75){};
\node[site=\sQ] at (13.790,1.75){};
\draw[bl,line width=.7pt,|-|] (6.150,2.15)--(8.150,2.15); \node[bt,fn,anchor=west] at (8.230,2.15){$1$};
\node[fn,anchor=west] at (0,1.07){\textbf{Round $t+1$.} These two agents step toward each other. Every other agent moves almost as before.};
\draw[rail] (0.600,0.35)--(2.599,0.35) (3.359,0.35)--(12.660,0.35) (13.420,0.35)--(14.040,0.35);
\node[bt] at (13.040,0.35){$\cdots$};
\node[bt] at (2.979,0.35){$\cdots$};
\node[bt] at (14.340,0.35){$\cdots$};
\draw[cellshut,fill=og!12] (6.170,0.15) rectangle (8.130,0.55);
\draw[cellbox] (9.370,0.15) rectangle (11.770,0.55);
\node[site=\sI,fill=bl!22] at (6.150,0.35){};
\node[site=\sI,fill=bl!22] at (8.150,0.35){};
\draw[new] (6.350,0.31) to[bend right=14] (7.950,0.31);
\node[site=\sM] at (0.600,0.35){};
\node[site=\sR] at (1.393,0.35){};
\node[site=\sR] at (2.186,0.35){};
\node[site=\sR] at (3.771,0.35){};
\node[site=\sR] at (4.564,0.35){};
\node[site=\sR] at (5.357,0.35){};
\node[site=\sI] at (6.350,0.35){}; \node[site=\sD] at (7.150,0.35){}; \node[site=\sI] at (7.950,0.35){};
\node[site=\sI] at (9.550,0.35){}; \node[site=\sD] at (10.570,0.35){}; \node[site=\sI] at (11.590,0.35){};
\node[site=\sQ] at (8.850,0.35){};
\node[site=\sQ] at (12.290,0.35){};
\node[site=\sQ] at (13.790,0.35){};
\draw[draw=og,line width=1.1pt,-{Stealth[length=4pt,width=3.6pt]}] (6.180,0.77)--(6.520,0.77);
\draw[draw=og,line width=1.1pt,-{Stealth[length=4pt,width=3.6pt]}] (8.120,0.77)--(7.780,0.77);
\end{tikzpicture}

%% file: figures/cell-settles.tex
\begin{tikzpicture}[hk]
\draw[guide] (4.000,4.2)--(4.000,0.72);
\draw[guide] (10.000,4.2)--(10.000,0.72);
\node[anchor=west,align=left,text=ink] at (0.05,4.35){\textbf{about to settle}, span $1$\\[1pt]{\hkfn\color{ink}both tensions $q$,}\\[-1pt]{\hkfn\color{ink}middle agent halfway}};
\draw[rail] (3.550,4.35)--(10.450,4.35);
\draw[cut] (5.500,4.63)--(5.500,3.63);
\draw[cut] (8.500,4.63)--(8.500,3.63);
\draw[bl,line width=1.4pt] (4.000,4.29) to[bend right=28] (7.000,4.29);
\draw[bl,line width=1.4pt] (7.000,4.29) to[bend right=28] (10.000,4.29);
\node[site=\sI] at (4.000,4.35){}; \node[site=\sD] at (7.000,4.35){}; \node[site=\sI] at (10.000,4.35){};
\node[above] at (4.000,4.55){$1$}; \node[above] at (7.000,4.59){$2q$}; \node[above] at (10.000,4.55){$1$};
\node[ot,fn,above] at (5.500,4.61){left cut}; \node[ot,fn,above] at (8.500,4.61){right cut};
\node[anchor=west,align=left] at (11.15,4.35){each tension $=\;2q\cdot\dfrac{1}{2}\;=\;q$};
\node[anchor=west,align=left,text=ink] at (0.05,2.70){\textbf{just settled}, span $1$\\[1pt]{\hkfn\color{ink}the agents see each other,}\\[-1pt]{\hkfn\color{ink}and nothing has moved}};
\draw[rail] (3.550,2.70)--(10.450,2.70);
\draw[cut] (5.500,2.98)--(5.500,1.98);
\draw[cut] (8.500,2.98)--(8.500,1.98);
\draw[bl,line width=1.4pt] (4.000,2.64) to[bend right=28] (7.000,2.64);
\draw[bl,line width=1.4pt] (7.000,2.64) to[bend right=28] (10.000,2.64);
\draw[new] (4.000,2.64) to[bend right=22] (10.000,2.64);
\node[site=\sI] at (4.000,2.70){}; \node[site=\sD] at (7.000,2.70){}; \node[site=\sI] at (10.000,2.70){};
\node[anchor=west,align=left] at (11.15,2.70){each tension $=\;2q\cdot\dfrac{1}{2}+1\;=\;q+1$};
\node[anchor=west,align=left,text=ink] at (0.05,1.05){\textbf{settled}, span $\frac{q}{q+1}$};
\draw[rail] (3.550,1.05)--(10.450,1.05);
\fill[og,opacity=.25] (4.000,0.85) rectangle (4.500,1.25);
\fill[og,opacity=.25] (9.500,0.85) rectangle (10.000,1.25);
\draw[cut] (5.750,1.33)--(5.750,0.33);
\draw[cut] (8.250,1.33)--(8.250,0.33);
\draw[bl,line width=1.4pt] (4.500,0.99) to[bend right=28] (7.000,0.99);
\draw[bl,line width=1.4pt] (7.000,0.99) to[bend right=28] (9.500,0.99);
\draw[new] (4.500,0.99) to[bend right=22] (9.500,0.99);
\node[site=\sI] at (4.500,1.05){}; \node[site=\sD] at (7.000,1.05){}; \node[site=\sI] at (9.500,1.05){};
\node[anchor=west,align=left] at (11.15,1.05){each tension $=\;2q\cdot\dfrac{q}{2(q+1)}+\dfrac{q}{q+1}\;=\;q$};
\end{tikzpicture}

%% file: figures/room-spreads.tex
\begin{tikzpicture}[hk]
\node[fn,anchor=west] at (0,1.07){\textbf{A few rounds later.} Their other neighbors follow, and then the next agents, so the motion spreads outward.};
\draw[rail] (0.600,0.35)--(2.599,0.35) (3.359,0.35)--(12.660,0.35) (13.420,0.35)--(14.040,0.35);
\node[bt] at (13.040,0.35){$\cdots$};
\node[bt] at (2.979,0.35){$\cdots$};
\node[bt] at (14.340,0.35){$\cdots$};
\draw[cellshut,fill=og!12] (6.270,0.15) rectangle (8.110,0.55);
\draw[cellbox] (9.330,0.15) rectangle (11.770,0.55);
\node[site=\sR,fill=bl!22] at (4.564,0.35){};
\node[site=\sR,fill=bl!22] at (5.357,0.35){};
\node[site=\sI,fill=bl!22] at (6.150,0.35){};
\node[site=\sD,fill=bl!22] at (7.150,0.35){};
\node[site=\sI,fill=bl!22] at (8.150,0.35){};
\node[site=\sQ,fill=bl!22] at (8.850,0.35){};
\node[site=\sI,fill=bl!22] at (9.550,0.35){};
\draw[new] (6.450,0.31) to[bend right=14] (7.930,0.31);
\node[site=\sM] at (0.600,0.35){};
\node[site=\sR] at (1.393,0.35){};
\node[site=\sR] at (2.186,0.35){};
\node[site=\sR] at (3.771,0.35){};
\node[site=\sR] at (4.604,0.35){};
\node[site=\sR] at (5.507,0.35){};
\node[site=\sI] at (6.450,0.35){}; \node[site=\sD] at (7.190,0.35){}; \node[site=\sI] at (7.930,0.35){};
\node[site=\sI] at (9.510,0.35){}; \node[site=\sD] at (10.570,0.35){}; \node[site=\sI] at (11.590,0.35){};
\node[site=\sQ] at (8.750,0.35){};
\node[site=\sQ] at (12.290,0.35){};
\node[site=\sQ] at (13.790,0.35){};
\draw[draw=og,line width=1.1pt,-{Stealth[length=4pt,width=3.6pt]}] (4.434,0.77)--(4.774,0.77);
\draw[draw=og,line width=1.1pt,-{Stealth[length=4pt,width=3.6pt]}] (5.337,0.77)--(5.677,0.77);
\draw[draw=og,line width=1.1pt,-{Stealth[length=4pt,width=3.6pt]}] (8.920,0.77)--(8.580,0.77);
\draw[draw=og,line width=1.1pt,-{Stealth[length=4pt,width=3.6pt]}] (9.700,0.77)--(9.360,0.77);
\node[fn] at (0.600,-0.11){endpoint};
\node[fn] at (13.790,-0.11){midpoint};
\end{tikzpicture}

%% file: figures/endpoint-moves-in.tex
\begin{tikzpicture}[hk]
\node[fn,anchor=west] at (0,2.36){\textbf{Top: once the motion dies down.} The cell has shrunk, and the other agents have spread out.};
\node[fn,anchor=west] at (0,1.98){\textbf{Bottom: after about $\tau$ rounds.} The endpoint has moved in by $1/(q+1)$, and the next cell settles.};
\draw[rail] (0.600,1.05)--(2.791,1.05) (3.551,1.05)--(12.630,1.05) (13.390,1.05)--(14.040,1.05);
\node[bt] at (13.010,1.05){$\cdots$};
\node[bt] at (3.171,1.05){$\cdots$};
\node[bt] at (14.340,1.05){$\cdots$};
\draw[cellshut,fill=og!12] (6.420,0.85) rectangle (8.200,1.25);
\draw[cellbox] (9.260,0.85) rectangle (11.700,1.25);
\draw[new] (6.600,1.01) to[bend right=14] (8.020,1.01);
\node[site=\sM] at (0.600,1.05){};
\node[site=\sR] at (1.457,1.05){};
\node[site=\sR] at (2.314,1.05){};
\node[site=\sR] at (4.029,1.05){};
\node[site=\sR] at (4.886,1.05){};
\node[site=\sR] at (5.743,1.05){};
\node[site=\sI] at (6.600,1.05){}; \node[site=\sD] at (7.310,1.05){}; \node[site=\sI] at (8.020,1.05){};
\node[site=\sI] at (9.440,1.05){}; \node[site=\sD] at (10.480,1.05){}; \node[site=\sI] at (11.520,1.05){};
\node[site=\sQ] at (8.730,1.05){};
\node[site=\sQ] at (12.230,1.05){};
\node[site=\sQ] at (13.790,1.05){};
\node[fn] at (0.600,1.51){endpoint};
\node[fn] at (13.790,1.51){midpoint};
\draw[rail] (1.230,0.25)--(3.229,0.25) (3.989,0.25)--(12.660,0.25) (13.420,0.25)--(14.040,0.25);
\node[bt] at (13.040,0.25){$\cdots$};
\node[bt] at (3.609,0.25){$\cdots$};
\node[bt] at (14.340,0.25){$\cdots$};
\draw[cellbox] (6.600,0.05) rectangle (8.360,0.45);
\draw[cellshut,fill=og!12] (9.410,0.05) rectangle (11.770,0.45);
\draw[draw=bl,line width=1.2pt] (6.780,0.21) to[bend right=14] (8.180,0.21);
\draw[new] (9.590,0.21) to[bend right=14] (11.590,0.21);
\node[site=\sM] at (1.230,0.25){};
\node[site=\sR] at (2.023,0.25){};
\node[site=\sR] at (2.816,0.25){};
\node[site=\sR] at (4.401,0.25){};
\node[site=\sR] at (5.194,0.25){};
\node[site=\sR] at (5.987,0.25){};
\node[site=\sI] at (6.780,0.25){}; \node[site=\sD] at (7.480,0.25){}; \node[site=\sI] at (8.180,0.25){};
\node[site=\sI] at (9.590,0.25){}; \node[site=\sD] at (10.590,0.25){}; \node[site=\sI] at (11.590,0.25){};
\node[site=\sQ] at (8.880,0.25){};
\node[site=\sQ] at (12.290,0.25){};
\node[site=\sQ] at (13.790,0.25){};
\draw[draw=og,line width=1pt,-{Stealth[length=3.2pt,width=3.2pt]}] (0.600,0.67)--(1.230,0.67);
\draw[draw=og,line width=1pt,-{Stealth[length=3.2pt,width=3.2pt]}] (1.457,0.67)--(2.023,0.67);
\draw[draw=og,line width=1pt,-{Stealth[length=3.2pt,width=3.2pt]}] (2.314,0.67)--(2.816,0.67);
\draw[draw=og,line width=1pt,-{Stealth[length=3.2pt,width=3.2pt]}] (4.029,0.67)--(4.401,0.67);
\draw[draw=og,line width=1pt,-{Stealth[length=3.2pt,width=3.2pt]}] (4.886,0.67)--(5.194,0.67);
\draw[draw=og,line width=1pt,-{Stealth[length=3.2pt,width=3.2pt]}] (5.743,0.67)--(5.987,0.67);
\draw[draw=og,line width=1pt,-{Stealth[length=3.2pt,width=3.2pt]}] (6.600,0.67)--(6.780,0.67);
\draw[draw=og,line width=1pt,-{Stealth[length=3.2pt,width=3.2pt]}] (7.310,0.67)--(7.480,0.67);
\draw[draw=og,line width=1pt,-{Stealth[length=3.2pt,width=3.2pt]}] (8.020,0.67)--(8.180,0.67);
\draw[draw=og,line width=1pt,-{Stealth[length=3.2pt,width=3.2pt]}] (8.730,0.67)--(8.880,0.67);
\draw[draw=og,line width=1pt,-{Stealth[length=3.2pt,width=3.2pt]}] (9.440,0.67)--(9.590,0.67);
\draw[draw=og,line width=1pt,-{Stealth[length=3.2pt,width=3.2pt]}] (10.480,0.67)--(10.590,0.67);
\draw[draw=og,line width=1pt,-{Stealth[length=3.2pt,width=3.2pt]}] (11.500,0.67)--(11.610,0.67);
\draw[draw=og,line width=1pt,-{Stealth[length=3.2pt,width=3.2pt]}] (12.205,0.67)--(12.315,0.67);
\end{tikzpicture}

%% file: sections/construction.tex
\section{Building the chain}\label{sec:construction}

In this section, we build the half-chain so that it goes through the cycle of \Cref{sec:cycle} once for every cell. Going from the endpoint to the midpoint, the half-chain has four parts. It starts with the \emph{tip}, which consists of the endpoint and the next two agents. Then comes the buffer, which we build in two parts, the \emph{outer buffer} and the \emph{inner buffer}. Finally, we put down the the cells, which alternate with individual agents that we call \emph{separators}.

\begin{figure}[ht]
\centering
\makebox[\textwidth][c]{\input{figures/half-chain}}
\caption{The left half-chain, with heavier agents drawn larger.}
\label{fig:half-chain}
\end{figure}
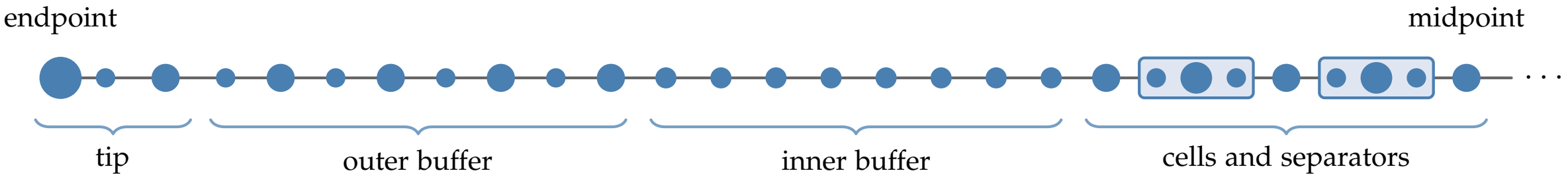

\subsection{The tip \textit{\&} the buffer}\label{sec:tip-buffer}

We start at the tip, whose agents $0$, $1$ and $2$ have masses $M$, $1$ and $q$. To keep the endpoint from speeding up, we build the tip so that \key{the endpoint sees only agent $1$ throughout}, while agent $1$ sees agent $2$. That is, we need
\[
  1-\dist(0,1)<\dist(1,2)\le1.
\]
Since the endpoint is heavy, $\dist(0,1)=F_0/M$ is small. It follows that $F_1=q\dist(1,2)$ must stay in a narrow window between $q\bigl(1-\dist(0,1)\bigr)$ and $q$.

On the other hand, the unsettled cells need their tensions above $q$, which means that the tensions have to increase from the tip toward the cells. Moreover, we keep the tensions of the tip a little below $q$ so that they are still at most $q$ after a cell settles and all the tensions rise. Therefore, the buffer has two jobs:

\begin{itemize}
    \item[(i)] To raise the tensions from a little below $q$ at the tip to $q$ at the cells, and
    \item[(ii)] To take up the room that a cell frees while every tension rises only a little, so that the tip stays in its narrow window.
\end{itemize}

We use the outer buffer to handle (i), by moving in along with the endpoint. During a cycle, for every agent of the outer buffer, we move it in by about $s$ in each round, just like the endpoint. By \Cref{lem:tension}, every such agent $j$ then has $F_j-F_{j-1}=\mu_j\sigma_js>0$. The tensions thus increase across the outer buffer, from the tip toward the cells.

To handle (ii), recall that when a cell settles, the other agents spread out and take up the room of length $\frac{1}{q+1}$ that it frees, which raises the tensions. But we want the tensions to rise only a little. When every tension rises by $d$, each $\dist(i,i+1)=F_i/(\mu_i\mu_{i+1})$ grows by $d/(\mu_i\mu_{i+1})$. The more agents there are, the less the tensions need to rise. Consequently, we make the inner buffer long. We also make it much longer than the outer buffer, so that it takes up almost all of this room. Then, the half-chain later shortens mostly in the inner buffer as well, and the outer buffer can keep moving in along with the endpoint.

\subsection{The half-chain in detail}\label{sec:masses}

We now list the agents in each part of the half-chain:

\begin{table}[ht]
\centering
\begin{tabular}{@{}ll@{}}
\toprule
Part & Masses, from the endpoint toward the midpoint\\
\midrule
Tip & $M$, $1$, $q$\\
Outer buffer & $m\sqrt{q+1}$ copies of $(1,q+1)$\\
Inner buffer & $m(q+1)$ agents of mass $\sqrt{q+1}$\\
Cells and separators & $m$ copies of $(q+1,1,2q,1)$, then the midpoint of mass $q+1$\\
\bottomrule
\end{tabular}
\caption{The left half-chain.}
\label{tab:masses}
\end{table}

We choose the masses in both parts of the buffer so that every agent sees only its two neighbors. For this, we make $\mu_i\mu_{i+1}=q+1$ for every pair of neighbors $i$ and $i+1$ there. Since we keep the tensions close to $q$, neighbors are then at distance $F_i/(q+1)\approx\frac{q}{q+1}<1$, while agents $i$ and $i+2$ are about $\frac{2q}{q+1}>1$ apart.

To keep the tensions close to $q$ between the cells as well, we place the separators there. Without them, two agents of mass $1$ from consecutive cells would be neighbors, and the tension between them would be at most $1$. We give each separator mass $q+1$ so that it sees only its two neighbors. As in the buffer, this makes $\mu_i\mu_{i+1}=q+1$ for a separator and the agent of mass $1$ next to it. Finally, we give the midpoint mass $q+1$ as well, so that it separates the last cell from its mirror image.

We can now count how much the tensions rise when a cell settles. Once the motion dies down, every tension has risen by about the same amount, say $d$. Outside this cell, the half-chain has become longer by about $\frac{1}{q+1}$, which is the room that the cell frees.

\begin{lemma}\label{lem:rise}
Suppose that every tension of the half-chain rises by $d$ while the interaction graph stays the same. Then, the half-chain becomes longer by $(1+o(1))md$, and all but an $o(1)$ fraction of this extra length lies in the inner buffer.\footnote{We write $o(1)$ for a quantity that we can make as small as we like by taking $q$ large first, and then $m$ large.}
\end{lemma}

\begin{proof}
We first look at the distance between two neighbors $i$ and $i+1$. Outside the settled cells, the only edge that crosses $\cut(i,i+1)$ is the one between $i$ and $i+1$. Therefore, $F_i=\mu_i\mu_{i+1}\dist(i,i+1)$, where $\dist(i,i+1)$ grows by $\frac{d}{\mu_i\mu_{i+1}}$. In a settled cell, the edge between $c$ and $c+2$ also crosses both cuts of the cell, so the distance between any two neighbors in the cell grows by even less than $\frac{d}{2q}$.

Now we go through the parts of the half-chain. The inner buffer has $m(q+1)$ agents, and neighbors there have $\mu_i\mu_{i+1}=q+1$. Thus, the inner buffer lengthens by about $m(q+1)\cdot\frac{d}{q+1}=md$. The outer buffer, the cells, and the separators have only about $2m\sqrt{q+1}+4m$ agents in total, and the distance between any two neighbors there grows by at most $\frac{d}{q+1}$. In total, these parts lengthen by $O\bigl(\frac{md}{\sqrt{q}}\bigr)=o(md)$. Putting everything together, the whole half-chain becomes longer by $(1+o(1))md$, with almost all of it in the inner buffer.
\end{proof}

From now on, we fix
\[
  d=\frac{1}{m(q+1)},
\]
so that by \Cref{lem:rise}, a rise of $d$ in every tension lengthens the half-chain by about $md=\frac{1}{q+1}$, the room that a cell frees.

\subsection{Reference tensions \textit{\&} the starting configuration}\label{sec:start}

We now choose the location (and hence, tension) of every agent at round $0$. Since the tensions determine how the agents move, it is enough to specify the locations at round $0$ only. As our system moves in cycles, we want round $0$ to look like a round in the middle of a cycle, just after the motion has died down.

For this, we give every cut a \emph{reference tension} that stays the same in every cycle. Roughly speaking, the reference tensions serve as a baseline that the tensions come back to at the end of every cycle. In our construction, once the motion at the start of a cycle dies down, \key{every tension stays close to its reference value, and all the tensions deviate from their reference values by about the same amount}. This amount starts at about $d$ and falls to $0$ as the endpoint moves in (see \Cref{fig:excess}). Then, the next cell settles and the cycle repeats.

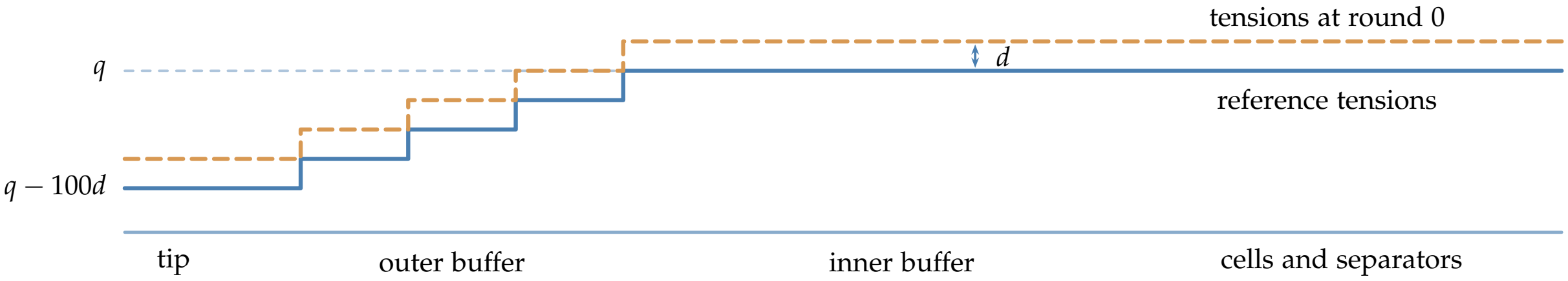
\begin{figure}[ht]
\centering
\makebox[\textwidth][c]{\input{figures/reference}}
\caption{The reference tensions along the half-chain and the tensions at round $0$.}
\label{fig:reference}
\end{figure}

We choose the reference tensions part by part, as \Cref{fig:reference} shows.
\begin{itemize}
\item From the inner buffer to the midpoint, we set all of them to $q$ because a cell settles when its tensions come down to $q$.
\item At the tip, we put them comfortably below $q$, say at about $q-100d$, so that the tensions of the tip stay below $q$ throughout. Indeed, during a cycle, these tensions differ from their reference values by less than $10d$ (see \Cref{sec:one-cycle}).
\item Between the endpoint and the inner buffer, we choose them so that every agent $j$ moves in by $s$ in each round, just like the endpoint. By \Cref{lem:tension}, this means that the reference tension on its right is larger than the one on its left by $\mu_j\sigma_js$.
\end{itemize}

To make these choices fit together, we choose the mass $M$ of the endpoint so that the reference tensions increase by about $100d$ in total from the tip to the inner buffer. Across the outer buffer, they increase by $sW$, where $W=\sum_{j\text{ in the outer buffer}}\mu_j\sigma_j$, so we need $sW=100d$, which gives $M=\Theta(m)$.\footnote{With $q$ fixed, we have $W=\Theta(m)$ and $d=\Theta(1/m)$. Therefore, $\frac{q}{M(M+1)}=s=\frac{100d}{W}=\Theta(1/m^2)$.} The whole chain then has $n=\Theta(m)$ agents. We now have what we promised in \Cref{sec:cycle}:
\begin{itemize}
\item The endpoint has mass $M=\Theta(n)$.
\item Each half-chain has $\Theta(n)$ cells.
\item Each cycle takes about $\tau=\Theta(n^2)$ rounds.
\end{itemize}

Finally, we come back to round $0$ and set every tension to its reference value plus $d$ (see \Cref{fig:reference}). In particular, every cell starts unsettled with span $1+\frac{d}{q}$. The first cycle begins when the cell closest to the endpoint settles. To turn these tensions into locations, we place the midpoint at the origin, and we make the right half-chain the mirror image of the left one. Every agent sees only its neighbors, so the interaction graph at round $0$ is indeed the chain of \Cref{thm:main}.

%% file: figures/half-chain.tex
\begin{tikzpicture}[hk]
\draw[rail] (0.4,0.0)--(14.9,0.0);
\node[bt] at (15.25,0.0){$\cdots$};
\draw[cellbox] (11.18,-0.2) rectangle (12.32,0.2);
\draw[cellbox] (12.98,-0.2) rectangle (14.12,0.2);
\node[site=\sM] at (0.4,0.0){};
\node[site=\sI] at (0.85,0.0){};
\node[site=\sQ] at (1.45,0.0){};
\node[site=\sI] at (2.05,0.0){};
\node[site=\sQ] at (2.6,0.0){};
\node[site=\sI] at (3.15,0.0){};
\node[site=\sQ] at (3.7,0.0){};
\node[site=\sI] at (4.25,0.0){};
\node[site=\sQ] at (4.8,0.0){};
\node[site=\sI] at (5.35,0.0){};
\node[site=\sQ] at (5.9,0.0){};
\node[site=\sR] at (6.45,0.0){};
\node[site=\sR] at (7,0.0){};
\node[site=\sR] at (7.55,0.0){};
\node[site=\sR] at (8.1,0.0){};
\node[site=\sR] at (8.65,0.0){};
\node[site=\sR] at (9.2,0.0){};
\node[site=\sR] at (9.75,0.0){};
\node[site=\sR] at (10.3,0.0){};
\node[site=\sQ] at (10.85,0.0){};
\node[site=\sI] at (11.35,0.0){};
\node[site=\sD] at (11.75,0.0){};
\node[site=\sI] at (12.15,0.0){};
\node[site=\sI] at (13.15,0.0){};
\node[site=\sD] at (13.55,0.0){};
\node[site=\sI] at (13.95,0.0){};
\node[site=\sQ] at (12.65,0.0){};
\node[site=\sQ] at (14.45,0.0){};
\node[fn,anchor=south] at (0.4,0.3){endpoint};
\node[fn,anchor=south] at (14.45,0.3){midpoint};
\draw[br=mirror] (0.15,-0.42)--(1.7,-0.42); \node[fn] at (0.92,-0.82){tip};
\draw[br=mirror] (1.9,-0.42)--(6.05,-0.42); \node[fn] at (3.97,-0.82){outer buffer};
\draw[br=mirror] (6.3,-0.42)--(10.4,-0.42); \node[fn] at (8.35,-0.82){inner buffer};
\draw[br=mirror] (10.65,-0.42)--(14.65,-0.42); \node[fn] at (12.65,-0.82){cells and separators};
\end{tikzpicture}

%% file: figures/reference.tex
\begin{tikzpicture}[hk]
\draw[guide] (0.3,2.0)--(15.0,2.0);
\node[fn,anchor=east] at (0.25,2.0){$q$};
\node[fn,anchor=east] at (0.25,0.8){$q-100d$};
\draw[draw=bl,line width=1.2pt] (0.3,0.8)--(2.1,0.8)--(2.1,1.1)--(3.2,1.1)--(3.2,1.4)--(4.3,1.4)--(4.3,1.7)--(5.4,1.7)--(5.4,2.0)--(15.0,2.0);
\draw[draw=og,line width=1.2pt,dash pattern=on 4pt off 2.5pt] (0.3,1.1)--(2.1,1.1)--(2.1,1.4)--(3.2,1.4)--(3.2,1.7)--(4.3,1.7)--(4.3,2.0)--(5.4,2.0)--(5.4,2.3)--(15.0,2.3);
\node[fn,anchor=south] at (12.6,2.32){tensions at round $0$};
\node[fn,anchor=north] at (12.6,1.95){reference tensions};
\draw[bl,line width=.7pt,{Stealth[length=3pt]}-{Stealth[length=3pt]}] (9.0,2.03)--(9.0,2.27); \node[fn,anchor=west] at (9.08,2.15){$d$};
\draw[axis] (0.3,0.35)--(15.0,0.35);
\foreach \lo/\hi/\lab in {0.3/1.3/tip,1.3/6.0/outer buffer,6.0/10.5/inner buffer,10.5/15.0/cells and separators}{\node[fn] at ({(\lo+\hi)/2},0.05){\lab};}
\end{tikzpicture}

%% file: sections/proof.tex
\section{Proof of \texorpdfstring{\Cref{thm:main}}{Theorem \ref{thm:main}}}\label{sec:proof}

Recall that the system cannot freeze as long as some cell is unsettled. So, for \Cref{thm:main}, we want the last cell to settle only after $\Omega(n^3)$ rounds. We have $\Theta(n)$ cells, and as we saw in \Cref{sec:cycle}, each cell that settles keeps the next one waiting for about $\tau=\Theta(n^2)$ rounds. However, a cycle may leave the tensions a little off from where it found them, and these errors might build up over $\Theta(n)$ cycles until we can no longer tell when the next cell settles. To rule this out, we first show that the cells settle one at a time, so that we only have to watch one cell in each cycle. Then, we follow the tensions through one cycle and see that the errors stay small. Meanwhile, we again take for granted that nobody starts or stops seeing anybody except when a cell settles, and we check this once we know the tensions.

\subsection{The cells settle one at a time}\label{sec:order}

We show that in each round, only the unsettled cell closest to the endpoint can settle. By \Cref{lem:span}, every other unsettled cell stays unsettled as long as the tensions on both of its cuts are above $q$. So, it is enough to show that the tension stays above $q$ on every cut between the unsettled cell closest to the endpoint and the midpoint.

At round $0$, all these tensions are $q+d$. However, the tensions of the tip are below $q$, and they might bring the others down over time because a new tension is a weighted average of old ones.

\begin{lemma}\label{lem:average}
Suppose that the edge between agents $i$ and $i+1$ is the only edge that crosses $\cut(i,i+1)$. Then, as long as it stays the only such edge, the tension on this cut one round later is a weighted average of $F_{i-1}$, $F_i$ and $F_{i+1}$, namely
\[
  \alpha F_{i-1}+(1-\alpha-\beta)F_i+\beta F_{i+1},
  \qquad\text{where } \alpha=\frac{\mu_{i+1}}{\sigma_i}\text{ and }\beta=\frac{\mu_i}{\sigma_{i+1}}.
\]
\end{lemma}

\begin{proof}
Since no other edge crosses the cut, $F_i=\mu_i\mu_{i+1}\dist(i,i+1)$. In one round, $\dist(i,i+1)$ grows by $s_{i+1}-s_i$. So, by \Cref{lem:tension}, the tension grows by
\[
  \mu_i\mu_{i+1}(s_{i+1}-s_i)
  =\mu_i\mu_{i+1}\left(\frac{F_{i+1}-F_i}{\mu_{i+1}\sigma_{i+1}}-\frac{F_i-F_{i-1}}{\mu_i\sigma_i}\right)
  =\beta(F_{i+1}-F_i)-\alpha(F_i-F_{i-1}),
\]
which gives the formula. For this to be a weighted average, we also need the weight $1-\alpha-\beta$ of $F_i$ to be nonnegative. Indeed, agents $i$ and $i+1$ see each other, so both $\sigma_i$ and $\sigma_{i+1}$ are at least $\mu_i+\mu_{i+1}$, and therefore $\alpha+\beta\le1$.
\end{proof}

Hence, a tension above $q$ stays above $q$ as long as the tensions on the two cuts next to it are above $q$ as well. In other words, tensions below $q$ spread only from one cut to the next. To reach the other unsettled cells, they have to cross both cuts of the unsettled cell closest to the endpoint. Of the two cuts of a cell, we call the one closer to the endpoint its \emph{outer cut} and the one closer to the midpoint its \emph{inner cut}. As we show now, tensions below $q$ may reach the outer cut of this cell, but they never reach its inner cut.

\begin{lemma}\label{lem:order}
In every round until the last cell settles, the tension is above $q$ on the inner cut of the unsettled cell closest to the endpoint, and on every cut between this cell and the midpoint. Therefore, the cells settle one at a time, with cells closer to the endpoint first.
\end{lemma}

\begin{proof}
We use induction on the rounds. At round $0$, the lemma holds because all these tensions are $q+d$. Now suppose that both claims of the lemma hold up to some round, and let the unsettled cell closest to the endpoint consist of agents $c$, $c+1$ and $c+2$. We want to show that one round later, the tension is still above $q$ on the inner cut of this cell and on every cut between this cell and the midpoint. For this, we want to use \Cref{lem:average} on all of these cuts, so we need only one edge to cross each of them. Indeed, the cells have settled in order so far, so neither this cell nor any cell between it and the midpoint has settled.

We start with the cuts between this cell and the midpoint. On such a cut, the new tension is a weighted average of the old tensions on this cut and on the two cuts next to it. All three are above $q$ by the induction hypothesis, and so is the new tension.

\begin{figure}[ht]
\centering
\input{figures/inner-cut}
\caption{The new tension on the inner cut is a weighted average of three old ones.}
\label{fig:inner-cut}
\end{figure}
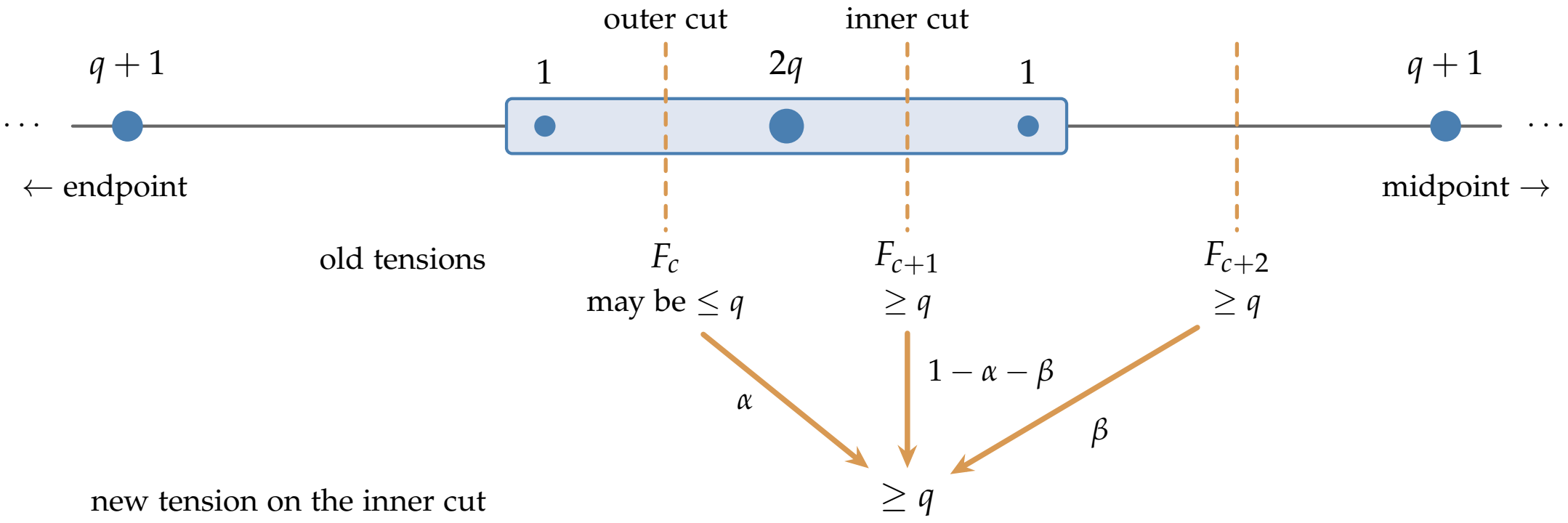

The inner cut needs more care because its new tension also depends on the old tension $F_c$ on the outer cut, which may be below $q$ (see \Cref{fig:inner-cut}). Luckily, the cell is unsettled, so $F_c+F_{c+1}>2q$ by \Cref{lem:span}. To use this, we pair $F_c$ with $F_{c+1}$ in the formula of \Cref{lem:average}, which leaves the weight $1-2\alpha-\beta$ on $F_{c+1}$. This weight is still positive.\footnote{On the inner cut, we have $\alpha=\frac{1}{2q+2}$ and $\beta=\frac{2q}{3q+2}<\frac{2}{3}$, so $1-2\alpha-\beta>\frac{1}{3}-\frac{1}{q+1}>0$.} Since $F_{c+1}$ and $F_{c+2}$ are above $q$, the new tension on the inner cut is
\begin{align*}
  \alpha F_c+(1-\alpha-\beta)F_{c+1}+\beta F_{c+2}
  &=\alpha(F_c+F_{c+1})+(1-2\alpha-\beta)F_{c+1}+\beta F_{c+2}\\
  &>\alpha\cdot2q+(1-2\alpha-\beta)q+\beta q=q.
\end{align*}

Thus, one round later, the tension is still above $q$ on the inner cut of this cell and on every cut between this cell and the midpoint. Both cuts of every other unsettled cell are among these cuts, so only this cell can settle in that round. If it does not settle, then we are done. If it does, the unsettled cell after it becomes the one closest to the endpoint. The new edge crosses only the two cuts of the cell that has just settled, and it raises their tensions. So, the tension is still above $q$ on the inner cut of the next cell and on every cut between the next cell and the midpoint, and the lemma holds in that round as well.
\end{proof}

\subsection{Analysis of one cycle}\label{sec:one-settling}

Now that we know which cell settles next, we want to know when. After a cell settles, the tensions eventually rise by about $d$, and the endpoint needs about $\tau$ rounds to lower them again. Hence, the next cell should settle about $\tau$ rounds later, as long as the errors stay small. We measure these errors whenever a cell settles, by how far each tension is from its reference value.\footnote{When we compare tensions with their reference values in such a round, we do not count the new edge yet because it raises the two tensions of the cell by about $1$ at once.} For \Cref{thm:main}, it is enough that the next cell waits for a constant fraction of $\tau$ rounds.

We defer the proof of the following lemma to \Cref{sec:one-cycle}.

\begin{lemma}\label{lem:one-cycle}
Suppose that a cell other than the last one settles, and that in this round, every tension is within $\frac{d}{100}$ of its reference value. Then the following hold.
\begin{itemize}
\item[(i)] The next cell settles at least $\frac{\tau}{200}$ rounds later.
\item[(ii)] In the round in which it settles, every tension is again within $\frac{d}{100}$ of its reference value.
\end{itemize}
Moreover, (ii) also holds in the round in which the first cell settles.
\end{lemma}

Let us see why we should believe this lemma. After a cell settles, three things move the tensions away from their reference values, and what they do simply adds up:

\begin{itemize}
    \item The new edge raises the two tensions of the settled cell by about $1$, and this extra tension then spreads along the half-chain until it raises every tension by about $d$. 
    \item The errors from the previous cycle even out in the same way, and they never grow because new tensions are weighted averages of old ones.
    \item The endpoint lowers all the tensions together as it moves in, by about $d$ in $\tau$ rounds.
\end{itemize} 

To see how these three give the lemma, we follow them through a cycle in two phases, one for (i) and one for (ii). We first look at the early rounds of the cycle, namely its first $\frac{\tau}{200}$ rounds, in which the extra tension is still spreading. The next cell stays unsettled in these rounds, even though its two tensions are only slightly above $q$ when the cycle begins. By \Cref{lem:order}, the tensions from the inner cut of the settled cell to the midpoint are all above $q$ at that point. Therefore, tensions below $q$ could reach the next cell only through this inner cut. But the tension on the inner cut stays above $q$ because the extra tension starts there. While it spreads, the inner cut always keeps enough of it to outweigh both the errors and the small amount by which the endpoint has lowered the tensions so far. So, the next cell does not settle in the early rounds, and this gives (i).

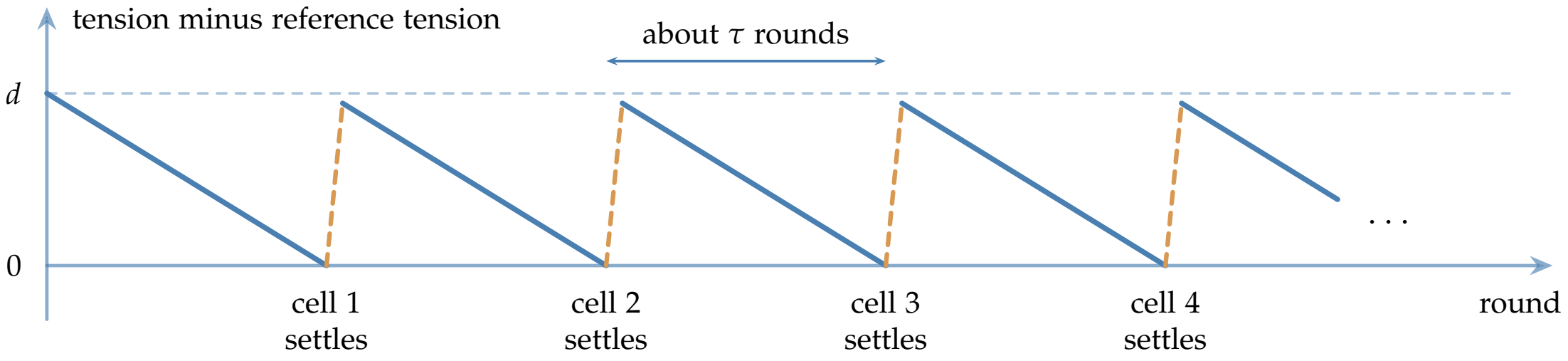
\begin{figure}[ht]
\centering
\input{figures/excess}
\caption{The tensions over time, compared with their reference values. The difference is about the same on all cuts, except in the early rounds of each cycle (dashed).}
\label{fig:excess}
\end{figure}

After the early rounds, the extra tension and the errors have evened out, and every tension is about $d$ above its reference value. From then on, all the tensions fall together as the endpoint moves in (see \Cref{fig:excess}). The next cell has reference tension $q$ on both of its cuts, so it settles once its two tensions are back at their reference values. At this point, all the other tensions are back near their reference values as well, so we also get (ii). For the first cell, there are no early rounds to worry about because every tension is exactly $d$ above its reference value at round $0$.

We can now apply the lemma to one cycle after another. Each cycle ends with every tension within $\frac{d}{100}$ of its reference value, and the lemma asks for nothing else at the start of the next one. Thus, as promised, the errors do not build up.

\subsection{The interaction graph}\label{sec:graph}

We can finally check what we have taken for granted, namely that nobody starts or stops seeing anybody except when a cell settles. The tensions tell us how far apart neighbors are, so we first bound the tensions. At the tip, we need finer bounds because $F_1$ has to stay in the narrow window as described in \Cref{sec:tip-buffer}.

\begin{lemma}\label{lem:bounds}
Until the last cell settles, every tension is between $q-o(1)$ and $q+\frac{1}{2}$, except for the two tensions of a cell in the round in which it settles. Moreover, $F_0$, $F_1$ and $F_2$ are always within $10d$ of their reference values.
\end{lemma}

We prove this lemma in \Cref{sec:one-cycle} by again adding up the extra tension from the new edge, the errors from the previous cycle and what the endpoint does. At the tip, each of them changes the tensions by only a few $d$. Near the settled cell, the extra tension is much larger and first raises the two tensions of the cell to about $q+1$. In the next round, the two agents on the outside of the cell step toward each other a lot and bring these tensions below $q+\frac{1}{2}$. From then on, the extra tension only spreads out further, so no tension gets above $q+\frac{1}{2}$ again before the next cell settles.

\begin{lemma}\label{lem:graph}
Until the last cell settles, the interaction graph changes only when a cell settles, and only by the new edge of this cell. In particular, the endpoint sees only agent $1$.
\end{lemma}

\begin{proof}[Proof sketch]
We use induction on the rounds. At round $0$, every agent sees only its neighbors, and the lemma holds. Now suppose that it holds up to some round. We want to know the tensions one round later, and for this, we use \Cref{lem:bounds}. It holds there because the locations one round later depend only on what the agents have seen up to this round.\footnote{To avoid assuming what we want to show, we compute the tensions of this new round on the interaction graph of the round before, as in \Cref{sec:one-cycle}. These tensions depend only on the new locations.} With these tensions, we want to show that one round later, two agents are within distance $1$ exactly when they are neighbors or the two agents on the outside of a settled cell. We check all pairs of agents in \Cref{sec:geometry}, and here we only look at the two most delicate places.

The first place is a settled cell, which has to keep its new edge. By \Cref{lem:room} and \Cref{lem:bounds}, we have $(2q+2)\dist(c,c+2)=F_c+F_{c+1}\le2q+1$ in every round after the cell settles, so its span stays below $1$.

The second place is the tip, where agent $1$ has to see agent $2$ but the endpoint must not. Both hold as long as $F_1$ stays in the window. For the upper end, which is $q$, we put the reference value of $F_1$ at about $q-100d$, and $F_1$ stays within $10d$ of this value, so it is always below $q$. For the lower end, $F_1$ never falls below about $q-110d$, and since $q$ is large, the lower end of the window is much lower than that (see \Cref{sec:geometry}).
\end{proof}

We have now ruled out both things that could break the cycle in \Cref{sec:cycle}. The cells settle one at a time. Moreover, the endpoint never sees a second agent, so it never speeds up.

\subsection{Wrapping up}\label{sec:count}

Finally, we prove the main theorem. 

\begin{proof}[Proof of \Cref{thm:main}]
Suppose that our chain has exactly $n$ agents. By \Cref{lem:one-cycle}, each of the $m$ cells of the half-chain, except the first, settles at least $\frac{\tau}{200}$ rounds after the one before it. With $m=\Theta(n)$ and $\tau=\Theta(n^2)$, the last cell thus settles after at least $(m-1)\frac{\tau}{200}=\Omega(n^3)$ rounds, as we wanted.
\end{proof}

%% file: figures/inner-cut.tex
\begin{tikzpicture}[hk]
\draw[rail] (0.4,0)--(13.4,0);
\draw[cellbox] (4.35,-0.25) rectangle (9.45,0.25);
\node[site=\sQ] at (0.9,0){}; \node[site=\sI] at (4.7,0){}; \node[site=\sD] at (6.9,0){}; \node[site=\sI] at (9.1,0){}; \node[site=\sQ] at (12.9,0){};
\node[above] at (0.9,0.25){$q+1$}; \node[above] at (4.7,0.25){$1$}; \node[above] at (6.9,0.25){$2q$}; \node[above] at (9.1,0.25){$1$}; \node[above] at (12.9,0.25){$q+1$};
\foreach \x in {5.8,8.0,11.0} \draw[cut] (\x,0.75)--(\x,-0.95);
\node[fn,above] at (5.8,0.75){outer cut}; \node[fn,above] at (8.0,0.75){inner cut};
\node[fn,anchor=east] at (0.3,0){$\cdots$}; \node[fn,anchor=west] at (13.5,0){$\cdots$};
\node[fn,anchor=north west] at (-0.2,-0.3){$\leftarrow$ endpoint}; \node[fn,anchor=north east] at (14.0,-0.3){midpoint $\rightarrow$};
\node at (5.8,-1.2){$F_c$}; \node at (8.0,-1.2){$F_{c+1}$}; \node at (11.0,-1.2){$F_{c+2}$};
\node[fn] (a) at (5.8,-1.62){may be $\le q$}; \node[fn] (b) at (8.0,-1.62){$\ge q$}; \node[fn] (e) at (11.0,-1.62){$\ge q$};
\node[fn,anchor=east] at (4.3,-1.2){old tensions};
\node[fn,anchor=east] at (4.3,-3.4){new tension on the inner cut};
\node (n) at (8.0,-3.4){$\ge q$};
\draw[mv] (a)--(n) node[fn,midway,left=4pt]{$\alpha$};
\draw[mv] (b)--(n) node[fn,pos=.3,right=1pt]{$1-\alpha-\beta$};
\draw[mv] (e)--(n) node[fn,midway,anchor=north west]{$\beta$};
\end{tikzpicture}

%% file: figures/excess.tex
\begin{tikzpicture}[hk]
\draw[axis,hktip] (0.6,-0.5)--(0.6,2.4); \node[fn,anchor=west] at (0.7,2.3){tension minus reference tension};
\draw[axis,hktip] (0.6,0)--(14.6,0); \node[fn,anchor=north] at (14.3,-0.1){round};
\draw[guide] (0.6,1.6)--(14.2,1.6);
\node[fn,anchor=east] at (0.5,1.6){$d$}; \node[fn,anchor=east] at (0.5,0){$0$};
\draw[bl,line width=1.4pt] (0.6,1.6)--(3.2,0);
\foreach \k/\x in {1/3.2,2/5.8,3/8.4}{
  \draw[og,line width=1.2pt,dash pattern=on 3pt off 2.5pt] (\x,0)--({\x+0.15},1.508);
  \draw[bl,line width=1.4pt] ({\x+0.15},1.508)--({\x+2.6},0);
  \node[fn,align=center,anchor=north] at (\x,-0.1){cell $\k$\\settles};}
\node[fn,align=center,anchor=north] at (11.0,-0.1){cell $4$\\settles};
\draw[og,line width=1.2pt,dash pattern=on 3pt off 2.5pt] (11.0,0)--(11.15,1.508);
\draw[bl,line width=1.4pt] (11.15,1.508)--(12.6,0.615);
\node[bt] at (13.1,0.4){$\cdots$};
\draw[bl,line width=.7pt,{Stealth[length=3pt]}-{Stealth[length=3pt]}] (5.8,1.9)--(8.4,1.9); \node[fn,anchor=south] at (7.1,1.92){about $\tau$ rounds};
\end{tikzpicture}

%% file: sections/appendix-one-cycle.tex
\section{Proofs of \texorpdfstring{Lemmas \ref{lem:one-cycle} \textit{\&} \ref{lem:bounds}}{Lemmas \ref{lem:one-cycle} \& \ref{lem:bounds}}}\label{sec:one-cycle}

We prove both lemmas by following the tensions through one cycle. As we saw in \Cref{sec:one-settling}, three things move the tensions away from their reference values, namely the new edge, the errors from the previous cycle and the endpoint, and what they do simply adds up. After some preparation, we follow the endpoint in \Cref{sec:app-endpoint} and the new edge in \Cref{sec:app-edge}. In \Cref{sec:app-errors}, we turn to the errors, and we see how they even out together with the extra tension from the new edge. As in \Cref{sec:proof}, we take for granted that the interaction graph changes only when a cell settles, and only by the new edge of this cell.

Throughout this appendix, we number the agents of the left half-chain $0,1,\dots,N$, so that agent $N$ is the midpoint.

\subsection{Averaging with both ends held still}\label{sec:app-averaging}

Observe that in every round of a cycle, the new locations of the agents are linear in their old locations. Indeed, every agent moves to a weighted average of the old locations, and the weights stay the same throughout the cycle because the interaction graph does. The tensions, in turn, are linear in the locations. For the sake of our proof, it is therefore convenient to decompose a round into the following two parts, to follow them separately, and to add up what they do to the tensions in the end.
\begin{itemize}
\item[(i)] Every agent other than the endpoint moves by the HK rule, while the endpoint stands still. Since the midpoint never moves, both ends stand still here.
\item[(ii)] The endpoint moves by the HK rule, and nobody else moves (\Cref{sec:app-endpoint}).
\end{itemize}

We first interpret (i) as a linear transformation, i.e., a matrix. Fix the interaction graph of a cycle,\footnote{Everything that we define in this section depends on this graph, but we omit it in our notation.} and let $P$ be the matrix such that (i) turns locations $y=(y_0,\dots,y_N)$ into $Py$. That is, $(Py)_0=y_0$, $(Py)_N=y_N$, and
\[
  (Py)_j=\frac{1}{\sigma_j}\sum_{k\text{ sees }j\text{, or }k=j}\mu_ky_k\qquad\text{for }0<j<N.
\]
More generally, we allow any $y\in\mathbb{R}^{N+1}$ as a list of locations, and we define its tensions as in \Cref{def:tension}, with the edges of the graph that we fixed and with $y_k-y_j$ in place of $\dist(j,k)$ for $j<k$. We write $F_i(y)$ for the tension of $y$ on $\cut(i,i+1)$ and $F(y)$ for the list of all these tensions. \Cref{lem:tension,lem:average} still hold for them, with the same proofs.

In this section, we show three facts about (i).
\begin{itemize}
\item Every new tension is a weighted average of the old tensions.
\item The length of the half-chain stays the same, and with it, a weighted average of all the tensions.
\item If all the tensions are equal, then no agent moves.
\end{itemize}

\begin{lemma}\label{lem:B-average}
For every $y$, every tension of $Py$ is a weighted average of the tensions of $y$, with weights that do not depend on $y$. In particular, every tension of $Py$ is between the smallest and the largest tension of $y$.
\end{lemma}

\begin{proof}
For a cut that only the edge between its two agents crosses, this is \Cref{lem:average}. At $\cut(0,1)$ and at $\cut(N-1,N)$, we set $\alpha=0$ and $\beta=0$, respectively, since $P$ moves neither agent $0$ nor agent $N$. It remains to look at the two cuts of a settled cell with agents $c$, $c+1$ and $c+2$. Here, $\sigma_c=\sigma_{c+2}=3q+3$ and $\sigma_{c+1}=2q+2$, so by \Cref{lem:tension}, these three agents move by
\[
  \frac{F_c-F_{c-1}}{3q+3},\qquad\frac{F_{c+1}-F_c}{2q(2q+2)}\qquad\text{and}\qquad\frac{F_{c+2}-F_{c+1}}{3q+3}.
\]
The tension on the outer cut is $F_c=2q(y_{c+1}-y_c)+(y_{c+2}-y_c)$, so one round later, it is
\begin{align*}
  &F_c+2q\left(\frac{F_{c+1}-F_c}{2q(2q+2)}-\frac{F_c-F_{c-1}}{3q+3}\right)+\frac{F_{c+2}-F_{c+1}}{3q+3}-\frac{F_c-F_{c-1}}{3q+3}\\
  &\qquad=\frac{(4q+2)F_{c-1}+(2q+1)F_c+F_{c+1}+2F_{c+2}}{6q+6}.
\end{align*}
By symmetry, the tension on the inner cut one round later is
\[
  \frac{(4q+2)F_{c+2}+(2q+1)F_{c+1}+F_c+2F_{c-1}}{6q+6}.\qedhere
\]
\end{proof}

We collect these weights in a matrix $Q$, so that $F(Py)=QF(y)$ for every $y$. After $t$ such rounds, the locations are $P^ty$, and their tensions are $Q^tF(y)$. Since the weights of an average are nonnegative, $Q$ keeps the order between two lists of tensions, i.e., if one list is at most another on every cut, then this is still so after we apply $Q$ to both.

For the second fact, we need to know how the length of $y$, i.e., $y_N-y_0$, depends on its tensions. As in the proof of \Cref{lem:rise}, we give each cut a weight, namely $w_i=\frac{1}{\mu_i\mu_{i+1}}$ if only the edge between $i$ and $i+1$ crosses $\cut(i,i+1)$, and $w_i=\frac{1}{2q+2}$ for each of the two cuts of a settled cell. We let $V=\sum_{i=0}^{N-1}w_i$.

\begin{lemma}\label{lem:B-length}
For every $y$, the list $Py$ has the same length as $y$, and this length is $y_N-y_0=\sum_iw_iF_i(y)$. Consequently, the weighted average $\sum_i\frac{w_i}{V}F_i$ of the tensions is the same for $Py$ as for $y$.
\end{lemma}

\begin{proof}
If only the edge between $i$ and $i+1$ crosses $\cut(i,i+1)$, then $F_i(y)=\mu_i\mu_{i+1}(y_{i+1}-y_i)$, i.e., $y_{i+1}-y_i=w_iF_i(y)$. For a settled cell with agents $c$, $c+1$ and $c+2$, we have $y_{c+2}-y_c=\frac{F_c(y)+F_{c+1}(y)}{2q+2}$ as in \Cref{lem:room}. Adding up over all cuts gives the formula. Since $P$ moves neither agent $0$ nor agent $N$, the length of $Py$ is that of $y$.
\end{proof}

\begin{lemma}\label{lem:B-fixed}
If all tensions of $y$ are equal, then $Py=y$.
\end{lemma}

\begin{proof}
By \Cref{lem:tension}, every agent $j$ other than the two ends moves by $\frac{F_j(y)-F_{j-1}(y)}{\mu_j\sigma_j}=0$, and $P$ moves neither of the two ends.
\end{proof}

For technical reasons, we frequently use one specific list of locations in the following sections, which we call $a$. In this list, we set $a_0=0$ and every tension equal to $\frac{1}{V}$, so $Pa=a$ by \Cref{lem:B-fixed}. Further, as in (the proof of) \Cref{lem:B-length}, we have $a_{i+1}-a_i=\frac{w_i}{V}$ on every cut, where the middle agent of a settled cell sits halfway between the other two, because the tensions on its two cuts are equal. Since $a_0=0$, we get $a_j=\frac{1}{V}\sum_{i<j}w_i$, i.e., $a_j$ is the fraction of $V$ that the cuts to the left of $j$ carry. In particular, $a_N=1$.

\subsection{Setting up one cycle}\label{sec:app-setup}

Now fix a cycle. We relabel the rounds so that the cycle begins in round $0$, in which a cell settles, and we let $T$ be the round in which the next cell settles. Until then, the interaction graph stays the same, and we compute all tensions on this graph. In particular, in round $T$, we do not count the new edge of the next cell yet, as in \Cref{sec:one-settling}. As before, we write $F_i$ for the tension on $\cut(i,i+1)$ in the round that we look at, and $\hat{F}_i$ for its reference value.

We want to know how far the tensions are from their reference values when the cycle begins, i.e., $r_i=F_i-\hat{F}_i$ in round $0$. Let $c$, $c+1$ and $c+2$ be the agents of the cell that settles in this round, and let $u$ be its span. As in \Cref{lem:one-cycle}, we assume that without the new edge of this cell, every tension is $\hat{F}_i+\eta_i$ for some error $\eta_i$ with $\lvert\eta_i\rvert\le\frac{d}{100}$. The new edge crosses only the two cuts of the cell and raises each of their tensions by $u$. So, $r=\eta+ub$, where $b=1$ on the two cuts of the cell and $b=0$ on every other cut. Since the cell settles in this round, we have $u\le1$. We also have $u=1-o(1)$. Indeed, both cuts of the cell have reference value $q$, so by \Cref{lem:span}, $2qu\ge2q-\frac{d}{50}$.

We follow the rounds before the first cell settles in the same way. In this case, round $0$ is the round in which the system starts, $T$ is the round in which the first cell settles, and $r_i=d$ on every cut by our choice in \Cref{sec:start}.

Last, we collect a few numerical facts about our construction, which we use throughout our analysis. Let $J$ be the last agent of the outer buffer, and recall from \Cref{sec:cycle} that $s=\frac{q}{M(M+1)}$.

\begin{lemma}\label{lem:sizes}
The following hold.
\begin{itemize}
\item[(i)] $M=\Theta(mq^{9/4})$.
\item[(ii)] $s\sum_{0<j\le J}\mu_j\sigma_j=(100+o(1))d$, i.e., the reference values rise by about $100d$ between the endpoint and the inner buffer.
\item[(iii)] $s\sum_{J<j<N}\mu_j\sigma_j=o(d)$.
\item[(iv)] $\sum_{0<j<N}\mu_j\sigma_j=O(d/s)=O(\tau/m)$.
\item[(v)] At the tip, i.e., for $i=0,1,2$, we have $\hat{F}_i=q-(100+o(1))d$.
\item[(vi)] $V=(1+o(1))m$, $a_J=o(1)$, and $a_j=1-o(1)$ for every agent $j$ of a cell, i.e., the cuts of the inner buffer carry almost all of $V$.
\end{itemize}
\end{lemma}

\begin{proof}
For (i), recall from \Cref{sec:start} that we chose $M$ so that $sW=100d$, where $W$ is the sum of $\mu_j\sigma_j$ over the outer buffer. Every copy of $(1,q+1)$ adds $\Theta(q^2)$ to $W$, so $W=\Theta(mq^{5/2})$. Since $M(M+1)=\frac{q}{s}=\frac{qW}{100d}=\Theta(m^2q^{9/2})$, we get $M=\Theta(mq^{9/4})$.

For (ii), the outer buffer adds exactly $sW=100d$. The tip adds $s(\mu_1\sigma_1+\mu_2\sigma_2)=s(M+q+1)+sq(q+2)$, which is $o(d)$. Indeed, by (i), we have $sq(q+2)=\frac{100d\,q(q+2)}{W}=O(d/\sqrt{q})$ and $s(M+q+1)\le2sM\le\frac{2q}{M}=O(q^{-1/4}d)$.

For (iii), an agent of the inner buffer has $\mu_j\sigma_j=3(q+1)$, or $O(q^{3/2})$ at the two ends of the inner buffer, and an agent of a cell or a separator has $\mu_j\sigma_j=O(q^2)$. So, the sum is $O(mq^2)$, and $s$ times it is $O(d/\sqrt{q})$.

For (iv), we simply add (ii) and (iii) and use $\frac{d}{s}=\frac{\tau}{m}$.

For (v), recall from \Cref{sec:start} that we chose the reference values so that $\hat{F}_j-\hat{F}_{j-1}=s\mu_j\sigma_j$ for $0<j\le J$, and $\hat{F}_i=q$ for $i\ge J$. So, $\hat{F}_2=q-sW=q-100d$, and $\hat{F}_1$ and $\hat{F}_0$ are lower by $s\mu_2\sigma_2$ and $s(\mu_1\sigma_1+\mu_2\sigma_2)$, which are $o(d)$ as we saw in (ii).

For (vi), by \Cref{lem:B-length}, if every tension rises by $d$, the half-chain becomes longer by $dV$. So, by \Cref{lem:rise}, $V=(1+o(1))m$, and the cuts in the inner buffer carry all but an $o(1)$ fraction of $V$. Since $a_j$ is the fraction of $V$ that the cuts to the left of $j$ carry, we get $a_J=o(1)$, and $a_j=1-o(1)$ for every agent $j$ of a cell.
\end{proof}

\subsection{The endpoint}\label{sec:app-endpoint}

We now study how the tensions change when the endpoint moves as well. Recall that a cycle begins with the tensions $\hat{F}+r$.

\begin{lemma}\label{lem:endpoint}
In every round $t\le\min(T,3\tau)$ and on every cut,
\begin{equation}\label{eq:split}
  F_i=\hat{F}_i-\frac{ts}{V}+(Q^tr)_i+o(d).
\end{equation}
\end{lemma}

Let us see where $-\frac{ts}{V}$ and $(Q^tr)_i$ come from. In $t$ rounds, the endpoint lowers the tensions by about $\frac{ts}{V}$ on every cut. The term $(Q^tr)_i$ is what becomes of $r$ on $\cut(i,i+1)$ after $t$ rounds with both ends held still, as in \Cref{sec:app-averaging}. While our lemma covers only the first $3\tau$ rounds of a cycle, this is enough because the next cell settles within $3\tau$ rounds, as we show in \Cref{sec:app-complete}.

\begin{proof}
In one round, the tensions $F$ turn into the tensions $F'$ with
\begin{equation}\label{eq:update}
  F'_0=(QF)_0-Mv\qquad\text{and}\qquad F'_i=(QF)_i\quad\text{for }i\ge1,
\end{equation}
where $v$ is how far the endpoint moves in this round. With both ends held still, the new tensions would be $QF$, as we saw in \Cref{sec:app-averaging}. Now the endpoint moves by $v$. Since it sees only agent $1$, this shortens just the edge between them and lowers the tension on $\cut(0,1)$ by $Mv$.

If the endpoint moved equally far in every round, we could solve \Cref{eq:update} exactly. However, as in \Cref{sec:cycle}, it moves by $\frac{F_0}{M(M+1)}=\frac{sF_0}{q}$, which changes a little from round to round because $F_0$ does. As long as $q-2\le F_0\le q+2$, the endpoint moves by an amount between $v_-=s\bigl(1-\frac{2}{q}\bigr)$ and $v_+=s\bigl(1+\frac{2}{q}\bigr)$.

Could these small differences add up over many rounds? Let us compare two simpler motions. In one, the endpoint moves by $v_-$ in every round, and in the other, it moves by $v_+$ in every round. In both motions, the agents start at the same locations as in the true motion, and every agent other than the endpoint follows the HK rule with the interaction graph of the cycle. We show that the two motions give nearly the same tensions, and that the true tensions stay between them.

Consider either of the two motions, and let $v$ be how far the endpoint moves in each round. Let us first find tensions $U$ that fall together, i.e., by the same amount on every cut. We set $U_0=\hat{F}_0$ and $U_j-U_{j-1}=v\mu_j\sigma_j(1-a_j)$ for $0<j<N$. By \Cref{lem:tension}, every agent $j$ with $0<j<N$ then moves by $v(1-a_j)$, and so do the endpoint and the midpoint, since $a_0=0$ and $a_N=1$. Moving every agent by $v$ changes no tension, and moving every agent $j$ by $-va_j$ lowers every tension by $\frac{v}{V}$, as $a$ has tension $\frac{1}{V}$ on every cut. The differences between the tensions do not change, so every tension falls by $\frac{v}{V}$ in every round.

Our motion starts with the tensions $\hat{F}+r$ in place of $U$. Write $G_i^v(t)$ for its tension on $\cut(i,i+1)$ in round $t$. Since the endpoint moves by $v$ in either case, the terms $-Mv$ in \Cref{eq:update} cancel when we take the difference. So, after $t$ rounds, the difference is $Q^t(\hat{F}+r-U)$, and we get
\begin{equation}\label{eq:constant}
  G_i^v(t)=U_i-\frac{tv}{V}+\bigl(Q^t(\hat{F}+r-U)\bigr)_i.
\end{equation}
Recall from \Cref{sec:start} that $\hat{F}_j-\hat{F}_{j-1}=s\mu_j\sigma_j$ for $0<j\le J$ and $\hat{F}_i=q$ for $i\ge J$. Since $U_0=\hat{F}_0$, it follows from \Cref{lem:sizes} that on every cut,
\[
  \lvert U_i-\hat{F}_i\rvert\le\lvert v-s\rvert\sum_{0<j<N}\mu_j\sigma_j+va_J\sum_{0<j\le J}\mu_j\sigma_j+v\sum_{J<j<N}\mu_j\sigma_j=o(d).
\]
Since $Q$ takes weighted averages, $Q^t(\hat{F}+r-U)=Q^tr+o(d)$. The only place in \Cref{eq:constant} where the difference between $v$ and $s$ can add up is the term $-\frac{tv}{V}$. But even there, $\frac{t\lvert v-s\rvert}{V}\le\frac{6\tau s}{qV}=o(d)$ for $t\le3\tau$, since $\tau s=md$. So, for $t\le3\tau$, \Cref{eq:split} holds with $G_i^v(t)$ in place of $F_i$ for both $v=v_-$ and $v=v_+$.

It remains to show that $G_i^{v_+}(t)\le F_i\le G_i^{v_-}(t)$ on every cut in every round $t\le\min(T,3\tau)$. We use induction on $t$. In round $0$, all three are equal. Suppose the inequalities hold in some round $t<\min(T,3\tau)$. Then
\[
  q-2\le G_0^{v_+}(t)\le F_0\le G_0^{v_-}(t)\le q+2,
\]
where the first and last inequalities follow from our estimate for $G_i^v(t)$. Indeed, $\hat{F}_0=q-O(d)$ and $\frac{ts}{V}=O(d)$, and $(Q^tr)_0$ is a weighted average of the $r_i$, where $-\frac{d}{100}\le r_i\le1+\frac{d}{100}$ on every cut. So, in the true motion, the endpoint moves by some $v$ between $v_-$ and $v_+$. Since $Q$ keeps the order and $-Mv_+\le -Mv\le -Mv_-$, the inequalities for round $t+1$ follow from \Cref{eq:update}. This proves the lemma.
\end{proof}

\subsection{The new edge}\label{sec:app-edge}

We now follow how the extra tension from the new edge spreads along the half-chain. Recall from \Cref{sec:app-setup} that this extra tension is $ub$ in round $0$, as $r=\eta+ub$ in a cycle. So, by \Cref{eq:split}, it has become $uQ^tb$ in round $t$. We start with what \Cref{lem:bounds} asks for, namely that every tension stays between $q-o(1)$ and $q+\frac{1}{2}$, and that the tensions at the tip stay within $10d$ of their reference values.

\begin{lemma}\label{lem:pulse}
For every $t\ge0$ and on every cut, we have $(Q^tb)_i\ge0$. Moreover, the following hold.
\begin{itemize}
\item[(i)] For every $t\ge1$ and on every cut, we have $(Q^tb)_i\le\frac{1}{3}$.
\item[(ii)] For every $t\ge0$ and for $i=0,1,2$, we have $(Q^tb)_i\le4d$.
\end{itemize}
\end{lemma}

\begin{proof}
On every cut, $b_i\ge0$, and hence $(Q^tb)_i\ge0$ by \Cref{lem:B-average}.

For (i), by \Cref{lem:B-average}, it suffices to show that $(Qb)_i\le\frac{1}{3}$ on every cut. By (the proof of) \Cref{lem:B-average}, we have $Qb=\frac{2q+2}{6q+6}=\frac{1}{3}$ on both cuts of the cell. By \Cref{lem:average}, on the cut to the left of the cell, $Qb=\frac{\mu_{c-1}}{\sigma_c}=\frac{q+1}{3q+3}=\frac{1}{3}$, and the same holds on the cut to the right of the cell. On every other cut, $Qb=0$.

For (ii), we go back to the locations, where we can compare with the list $a$ from \Cref{sec:app-averaging}, which $P$ leaves unchanged. Let $g$ be the locations with $g_0=0$ and tensions $b$, so that $Q^tb$ is the list of tensions of $P^tg$. We claim that for every $t\ge0$ and every agent $j$,
\[
  0\le(P^tg)_j\le\kappa a_j,\qquad\text{where }\kappa=\frac{1}{(q+1)a_c}.
\]
This gives (ii), because $a_j$ is tiny at the tip. Indeed, for $i=0,1,2$, only the edge between $i$ and $i+1$ crosses $\cut(i,i+1)$, so the tension of $P^tg$ there is
\[
  \mu_i\mu_{i+1}\bigl((P^tg)_{i+1}-(P^tg)_i\bigr)\le\mu_i\mu_{i+1}\kappa a_{i+1}\le\frac{3\kappa}{V}=(3+o(1))d.
\]
For the second inequality, we use that $\mu_0\mu_1=M\ge q$ and $\mu_1\mu_2=\mu_2\mu_3=q$, so $a_{i+1}\le\frac{i+1}{\mu_i\mu_{i+1}V}$. For the last equality, we use that $\kappa=\frac{1+o(1)}{q+1}$ and $V=(1+o(1))m$ by \Cref{lem:sizes}(vi).

It remains to show the claim. By \Cref{lem:room}, we have $g_j=0$ for $j\le c$, $g_{c+1}=\frac{1}{2q+2}$ and $g_j=\frac{1}{q+1}$ for $j\ge c+2$. So, $0\le g_j\le\kappa a_j$ for every $j$, because $g_j=0$ for $j\le c$, and $g_j\le\frac{1}{q+1}=\kappa a_c\le\kappa a_j$ for $j>c$. To carry these inequalities over to $P^tg$, we use that the entries of $P$ are nonnegative, so $P$ keeps the order between two lists of locations, as $Q$ does between two lists of tensions. Since $Pa=a$, the claim follows.
\end{proof}

We now turn to \Cref{lem:one-cycle}(i). There, we need the inner cut of the cell that settled in round $0$ to keep enough of the extra tension, so that it outweighs the errors and the small amount by which the endpoint lowers the tensions in the early rounds. For such a lower bound, which has to hold in every round, it helps that $P$ is symmetric. To make this precise, for two lists of locations $y$ and $z$ with $y_0=y_N=0$ and $z_0=z_N=0$, we let $\langle y,z\rangle=\sum_{0<j<N}\mu_j\sigma_jy_jz_j$. As this symmetry speaks about inner products while we care about tensions, we also want to write a single tension as an inner product. For this, for every $\cut(i,i+1)$, we let $h^{(i)}$ be the list of locations with $h^{(i)}_j=-a_j$ for $j\le i$ and $h^{(i)}_j=1-a_j$ for $j>i$. Since $a_0=0$ and $a_N=1$, we have $h^{(i)}_0=h^{(i)}_N=0$.

\begin{lemma}\label{lem:symmetric}
For all lists of locations $y$ and $z$ with $y_0=y_N=0$ and $z_0=z_N=0$, we have $\langle Py,z\rangle=\langle y,Pz\rangle$, i.e., $P$ is symmetric for this inner product. On these lists, every eigenvalue $\lambda$ of $P$ satisfies $-1+\frac{2}{n}\le\lambda\le1$. Moreover, on every cut,
\[
  F_i(z)=\langle h^{(i)},z-Pz\rangle.
\]
\end{lemma}

\begin{proof}
If two agents $j$ and $k$ see each other, then the weight of $z_k$ in $\mu_j\sigma_j(Pz)_j$ is $\mu_j\mu_k$, which is also the weight of $z_j$ in $\mu_k\sigma_k(Pz)_k$. Hence, $\langle Py,z\rangle=\langle y,Pz\rangle$, and the eigenvalues $\lambda$ of $P$ are real. Every agent $j$ puts weight $\frac{\mu_j}{\sigma_j}\ge\frac{1}{n}$ on itself, since $\sigma_j\le n$, and its weights add up to at most $1$, so $-1+\frac{2}{n}\le\lambda\le1$.

For the last claim, by \Cref{lem:tension}, we have $\mu_j\sigma_j\bigl(z_j-(Pz)_j\bigr)=F_{j-1}(z)-F_j(z)$ for $0<j<N$. Since $h^{(i)}_0=h^{(i)}_N=0$, we can collect the terms with each tension and get
\[
  \langle h^{(i)},z-Pz\rangle=\sum_{0<j<N}h^{(i)}_j\bigl(F_{j-1}(z)-F_j(z)\bigr)=\sum_\ell\bigl(h^{(i)}_{\ell+1}-h^{(i)}_\ell\bigr)F_\ell(z)=F_i(z)-\sum_\ell\frac{w_\ell}{V}F_\ell(z).
\]
In the last step, we use that $h^{(i)}_{\ell+1}-h^{(i)}_\ell=-\frac{w_\ell}{V}$ for every $\ell\ne i$, and that $h^{(i)}_{i+1}-h^{(i)}_i=1-\frac{w_i}{V}$. By \Cref{lem:B-length}, the last sum is the length of $z$ divided by $V$, which is $0$.
\end{proof}

We can now show the lower bound.

\begin{lemma}\label{lem:pulse-lower}
For every $t\ge0$, on the inner cut of the cell that settled in round $0$, we have $(Q^tb)_{c+1}\ge\frac{d}{10}$.
\end{lemma}

\begin{proof}
To use \Cref{lem:symmetric}, we go back to the locations once more. Let $H$ be the list of locations with $H_j=0$ for $j\le c+1$ and $H_j=1$ for $j\ge c+2$, and let $h=h^{(c+1)}$, so that $H=a+h$. We first show that for every even $t$,
\[
  (2q+1)(Q^tb)_{c+1}\ge F_{c+1}(P^tH)=\frac{1}{V}+\langle h,P^th-P^{t+1}h\rangle\ge\frac{1}{V}.
\]
For the first inequality, observe that $H$ has tension $1$ on the outer cut of the cell, $2q+1$ on the inner cut, and $0$ on every other cut. So, $F(H)\le(2q+1)b$ on every cut, and since $Q$ keeps the order, $F(P^tH)\le(2q+1)Q^tb$. For the equality, since $Pa=a$, we have $P^tH=a+P^th$. Here, $a$ has tension $\frac{1}{V}$ on every cut, and by \Cref{lem:symmetric} with $z=P^th$, the tension of $P^th$ on the inner cut is $\langle h,P^th-P^{t+1}h\rangle$. For the last inequality, we use that $P$ is symmetric to move half of the rounds to the other side, and that its eigenvalues are at most $1$, and get
\[
  \langle h,P^th-P^{t+1}h\rangle=\langle P^{t/2}h,P^{t/2}h-P^{t/2+1}h\rangle\ge0.
\]
Hence $(Q^tb)_{c+1}\ge\frac{1}{(2q+1)V}$ for every even $t$. For odd $t$, we lose a factor of $3$. Indeed, recall from the proof of \Cref{lem:pulse} that $Qb=\frac{1}{3}$ on both cuts of the cell, so $Qb\ge\frac{1}{3}b$, and since $Q$ keeps the order, $Q^tb\ge\frac{1}{3}Q^{t-1}b$. In all cases, $(Q^tb)_{c+1}\ge\frac{1}{3(2q+1)V}=(\frac{1}{6}+o(1))d$ by \Cref{lem:sizes}(vi).
\end{proof}

\subsection{The errors}\label{sec:app-errors}

We now turn to \Cref{lem:one-cycle}(ii). There, we need the errors and the extra tension to have evened out when the next cell settles, so that all the tensions are back near their reference values together. As the next cell settles only after the early rounds, it is enough that from round $\frac{\tau}{200}$ on, $Q^tr$ is almost the same on every cut. This common value must then be the weighted average $\bar{r}=\sum_i\frac{w_i}{V}r_i$. Indeed, by \Cref{lem:B-length}, this weighted average is the same for $Q^tr$ as for $r$.

\begin{lemma}\label{lem:even-out}
In a cycle, $\lvert\bar{r}\rvert\le2d$, and for every $t\ge\frac{\tau}{200}$ and on every cut, $(Q^tr)_i=\bar{r}+o(d)$.
\end{lemma}

\begin{proof}
Recall that $r=\eta+ub$, and that the two cuts of the cell have weight $\frac{1}{2q+2}$ each. Thus
\[
  \bar{r}=\sum_i\frac{w_i}{V}\eta_i+\frac{u}{(q+1)V},
\]
where $\bigl\lvert\sum_i\frac{w_i}{V}\eta_i\bigr\rvert\le\frac{d}{100}$ and $\frac{u}{(q+1)V}=(1+o(1))d$. Together, $\lvert\bar{r}\rvert\le2d$.

For the rest of the lemma, we recall that $P$ is symmetric. Let $z$ be the list of locations with $z_0=0$ and tension $r_i-\bar{r}$ on every cut, so that $z_N=\sum_iw_i(r_i-\bar{r})=0$ by \Cref{lem:B-length}. Then $z+V\bar{r}a$ has tension $r_i$ on every cut, and $P^t$ turns it into $P^tz+V\bar{r}a$ because $Pa=a$. Hence, $(Q^tr)_i=\bar{r}+F_i(P^tz)$, and we want every tension of $P^tz$ to be $o(d)$. By \Cref{lem:symmetric} and Cauchy--Schwarz, we have
\[
  \lvert F_i(P^tz)\rvert=\bigl\lvert\langle h^{(i)},P^tz-P^{t+1}z\rangle\bigr\rvert\le\lVert h^{(i)}\rVert\,\lVert P^tz-P^{t+1}z\rVert,
\]
where $\lVert x\rVert^2=\langle x,x\rangle$. We show the following three claims.
\begin{itemize}
\item[(i)] On every cut, $\lVert h^{(i)}\rVert^2=O(\tau/m)$.
\item[(ii)] For every $t\ge\frac{\tau}{200}$, we have $\lVert P^tz-P^{t+1}z\rVert=O(\lVert z\rVert/\tau)$.
\item[(iii)] $\lVert z\rVert^2=o(md^2\tau)$.
\end{itemize}
Together, they imply the lemma, since
\[
  \lvert F_i(P^tz)\rvert\le O\Bigl(\sqrt{\frac{\tau}{m}}\Bigr)\cdot O\Bigl(\frac{\lVert z\rVert}{\tau}\Bigr)=O\Bigl(\frac{\lVert z\rVert}{\sqrt{m\tau}}\Bigr)=o(d).
\]

For (i), we have $-1\le h^{(i)}_j\le1$ for every agent $j$, so $\lVert h^{(i)}\rVert^2\le\sum_{0<j<N}\mu_j\sigma_j=O(\tau/m)$ by \Cref{lem:sizes}(iv).

For (ii), by \Cref{lem:symmetric}, the lists of locations $x$ with $x_0=x_N=0$ have an orthonormal basis of eigenvectors of $P$, with eigenvalues $\lambda$ between $-1+\frac{2}{n}$ and $1$. So, $\lVert P^tz-P^{t+1}z\rVert\le\max_\lambda\lvert1-\lambda\rvert\lvert\lambda\rvert^t\lVert z\rVert$. If $\lambda\ge0$, then $(1-\lambda)\lambda^t\le\frac{1}{t+1}\le\frac{200}{\tau}$. If $\lambda<0$, then $(1-\lambda)\lvert\lambda\rvert^t\le2(1-\frac{2}{n})^t\le2e^{-2t/n}$, which is much smaller than $\frac{1}{\tau}$, since $t\ge\frac{\tau}{200}=\Theta(n^2)$.

For (iii), we first show that $z_j=o(md)$ for $j\le J$, and that $z_j=O(md)$ for every other agent $j$. As in (the proof of) \Cref{lem:B-length}, we have $z_j=\sum_{i<j}w_iF_i(z)$ for every agent $j$ other than the middle agent of a settled cell. Here, $\lvert F_i(z)\rvert=\lvert\eta_i+ub_i-\bar{r}\rvert\le3d+b_i$, and the two cuts with $b_i=1$ have weight $\frac{1}{2q+2}$ each. So, $\lvert z_j\rvert\le3dVa_j+\frac{1}{q+1}=O(md)$, as $V=(1+o(1))m$ by \Cref{lem:sizes}(vi). For $j\le J$, every cut to the left of $j$ has $b_i=0$, so $\lvert z_j\rvert\le3dVa_J=o(md)$, as $a_J=o(1)$. Finally, in a settled cell consisting of agents $k$, $k+1$ and $k+2$, we have $2q(z_{k+1}-z_k)=F_k(z)-(z_{k+2}-z_k)$, where $\lvert F_k(z)\rvert\le2$ and $z_{k+2}-z_k=O(md)$. Therefore, $z_{k+1}=z_k+O\bigl(\frac{1}{q}\bigr)=O(md)$ as well. Thus, by \Cref{lem:sizes}(ii) and (iii), we have
\[
  \lVert z\rVert^2\le o\bigl((md)^2\bigr)\sum_{0<j\le J}\mu_j\sigma_j+O\bigl((md)^2\bigr)\sum_{J<j<N}\mu_j\sigma_j=o\Bigl((md)^2\cdot\frac{d}{s}\Bigr)=o\bigl(md^2\tau\bigr).\qedhere
\]
\end{proof}

\subsection{Completing the proofs}\label{sec:app-complete}

We now put the parts together. In a cycle, $r=\eta+ub$, so in every round $t\le\min(T,3\tau)$, \Cref{eq:split} reads
\begin{equation}\label{eq:sum}
  F_i=\hat{F}_i-\frac{ts}{V}+(Q^t\eta)_i+u(Q^tb)_i+o(d).
\end{equation}
Throughout, we use that $\frac{\tau s}{V}=(1+o(1))d$, i.e., the endpoint lowers every tension by about $d$ in $\tau$ rounds, and that $\lvert(Q^t\eta)_i\rvert\le\frac{d}{100}$ by \Cref{lem:B-average}.

\begin{proof}[Proof of \Cref{lem:one-cycle}]
Consider the cycle that begins when the cell in the lemma settles.

We start with (i). As promised in \Cref{sec:one-settling}, the extra tension keeps the next cell from settling in the early rounds. More precisely, we show that in every round $t\le\min(T,\frac{\tau}{200})$, the tension is above $q$ on the inner cut of the cell that settled in round $0$ and on every cut between this cut and the midpoint. Both cuts of the next cell are among them, so by \Cref{lem:span}, its span is above $1$ in all these rounds. Hence, $T>\frac{\tau}{200}$, which gives (i).

For the inner cut, we use \Cref{eq:sum}. This cut has reference value $q$, and $\frac{ts}{V}\le\frac{\tau s}{200V}=(1+o(1))\frac{d}{200}$. So, by \Cref{lem:pulse-lower}, its tension in round $t$ is at least
\[
  q-(1+o(1))\frac{d}{200}-\frac{d}{100}+\frac{ud}{10}-o(d)>q.
\]
For the other cuts, we use induction on $t$. In round $0$, their tensions are above $q$ by (the proof of) \Cref{lem:order}. Each of these cuts is crossed by only one edge, so by \Cref{lem:average}, its new tension is a weighted average of old tensions on cuts from the inner cut onward, and these are all above $q$.

For (ii), by \Cref{eq:split} and \Cref{lem:even-out}, in every round $t$ with $\frac{\tau}{200}\le t\le\min(T,3\tau)$, we have
\[
  F_i=\hat{F}_i+\bar{r}-\frac{ts}{V}+o(d)
\]
on every cut. We first make sure that $T\le3\tau$, so that this holds in round $T$. Suppose that $T>3\tau$, and look at round $t=\lfloor3\tau\rfloor$. Since $\bar{r}\le2d$ and $\frac{ts}{V}=(3-o(1))d$, every tension is below its reference value in this round. In particular, both tensions of the next cell are below $q$, so by \Cref{lem:span}, its span is below $1$, and it would have settled by then.

Now we look at round $T$, where $T\ge\frac{\tau}{200}$ by (i). We want to show that $\frac{Ts}{V}=\bar{r}+o(d)$, i.e., that by round $T$, the endpoint has lowered the tensions by just what the new edge and the errors added on average. Then every tension in round $T$ is within $o(d)\le\frac{d}{100}$ of its reference value, which is (ii). Recall that both cuts of the next cell have reference value $q$. Until round $T$, the next cell is the unsettled cell closest to the endpoint. So, by (the proof of) \Cref{lem:order}, the tension on its inner cut is above $q$ in round $T$, where we do not count the new edge of this cell yet. This gives $\frac{Ts}{V}\le\bar{r}+o(d)$. On the other hand, the next cell has span at most $1$ in round $T$, so by \Cref{lem:span}, its two tensions add up to at most $2q$. This gives $\frac{Ts}{V}\ge\bar{r}-o(d)$.

It remains to show (ii) for the round in which the first cell settles. Before this round, $r_i=d$ on every cut, so $Q^tr=r$ and $\bar{r}=d$. So, by \Cref{eq:split}, the equation above holds in every round $t\le\min(T,3\tau)$, and both arguments for (ii) apply as they are.
\end{proof}

\begin{proof}[Proof of \Cref{lem:bounds}]
Every round until the last cell settles lies in some cycle or comes before the first cell settles. In both cases, we saw in the proof of \Cref{lem:one-cycle} that $T\le3\tau$. Hence, \Cref{eq:split} holds in every such round, with $0\le\frac{ts}{V}\le(3+o(1))d$.

Before the first cell settles, $Q^tr=d$ on every cut, so every tension is within $3d$ of its reference value.

In a cycle, we use \Cref{eq:sum}. By \Cref{lem:pulse}, we have $(Q^tb)_i\ge0$, so $F_i\ge\hat{F}_i-4d$ on every cut. At the tip, by \Cref{lem:pulse}(ii) and $u\le1$, we have $F_i\le\hat{F}_i+5d$ for $i=0,1,2$. On the other cuts, by \Cref{lem:pulse}(i), we have $F_i\le\hat{F}_i+\frac{1}{3}+\frac{d}{50}$ in every round $t\ge1$. In round $0$, we have $F_i=\hat{F}_i+\eta_i$ on every cut other than the two cuts of the cell that settles.

Altogether, $F_0$, $F_1$ and $F_2$ are always within $10d$ of their reference values. Since $q-(100+o(1))d\le\hat{F}_i\le q$ on every cut, every other tension is between $q-o(1)$ and $q+\frac{1}{2}$, except for the two tensions of a cell in the round in which it settles.
\end{proof}

%% file: sections/appendix-geometry.tex
\section{Proof of \texorpdfstring{\Cref{lem:graph}}{Lemma \ref{lem:graph}}}\label{sec:geometry}

We now check all pairs of agents to complete the proof of \Cref{lem:graph}. Consider a round before the last cell settles in which \Cref{lem:bounds} holds. We show that in this round, two agents are within distance $1$ exactly when they are neighbors or the two agents on the outside of a settled cell, including a cell that settles in this round.

Since the agents keep their order, the distance between two agents is the sum of the distances between the neighbors in between. So, we first bound the distance between two neighbors, and then we add these bounds up. As our chain is symmetric, it is enough to bound the distance between two neighbors in the left half-chain.

We read these distances off the tensions. By \Cref{lem:bounds}, every tension is between $q-1$ and $q+\frac{1}{2}$, except for the two tensions of a cell that settles in this round. For such a cell, we do not count the new edge yet, as in \Cref{sec:one-settling}, and by \Cref{lem:one-cycle}, its two tensions are then within $\frac{d}{100}$ of $q$. At the tip, we need finer bounds. By \Cref{lem:sizes}(v), the reference values of $F_1$ and $F_2$ are $q-(100+o(1))d$, and by \Cref{lem:bounds}, $F_1$ and $F_2$ stay within $10d$ of them. So, $F_1<q$, $F_2<q$ and $F_1\ge q-111d$.

These bounds on the tensions turn into bounds on the distance between two neighbors $i$ and $i+1$, namely
\begin{equation}\label{eq:gap}
  \frac{q-2}{\mu_i\mu_{i+1}}\le\dist(i,i+1)\le\frac{q+\frac{1}{2}}{\mu_i\mu_{i+1}}.
\end{equation}
Indeed, if only the edge between $i$ and $i+1$ crosses $\cut(i,i+1)$, then $\mu_i\mu_{i+1}\dist(i,i+1)=F_i$. This includes the two cuts of a cell that settles in this round, as we do not count its new edge yet. In a cell with agents $c$, $c+1$ and $c+2$ that settled earlier, the edge between $c$ and $c+2$ also crosses both cuts of the cell, so $2q\dist(c,c+1)=F_c-\dist(c,c+2)$. As we saw in the proof of \Cref{lem:graph}, $\dist(c,c+2)<1$, which gives \Cref{eq:gap}. The same holds for $\dist(c+1,c+2)$.

We now go through all pairs of agents.

\paragraph{Neighbors (pairs of agents of the form $i$ and $i+1$).} We want every two neighbors to be less than $1$ apart. By \Cref{tab:masses}, we have $\mu_0\mu_1=M$ and $\mu_1\mu_2=\mu_2\mu_3=q$. Moreover, $\mu_i\mu_{i+1}=2q$ on the two cuts of a cell, $\mu_i\mu_{i+1}=(q+1)^{3/2}$ where the inner buffer meets the outer buffer and where it meets the first separator, and $\mu_i\mu_{i+1}=q+1$ for all other neighbors. Wherever $\mu_i\mu_{i+1}\ge q+1$, the two neighbors are less than $1$ apart by \Cref{eq:gap}. So are agents $1$ and $2$, and agents $2$ and $3$, since $F_1<q$ and $F_2<q$.

\paragraph{Pairs of agents of the form $i$ and $i+2$.} If they are the two agents on the outside of a cell, then they are within distance $1$ exactly when the cell has settled. Indeed, as above, a settled cell has span less than $1$. A cell that settles in this round has span at most $1$, and an unsettled cell has span more than $1$, by \Cref{def:cell}.

Every other pair $i$ and $i+2$ is more than $1$ apart. We start with the endpoint and agent $2$. This is the lower end of the window in \Cref{sec:tip-buffer}, and here we need the endpoint to be far enough from agent $1$. We have $\dist(0,2)=\frac{F_0}{M}+\frac{F_1}{q}$, so we need $\frac{F_0}{M}>1-\frac{F_1}{q}$. Here, $1-\frac{F_1}{q}\le\frac{111d}{q}$ since $F_1\ge q-111d$, and $\frac{F_0}{M}\ge\frac{q}{2M}$. So, it is enough that $\frac{q^2}{2M}>111d$. By \Cref{lem:sizes}(i), $M=\Theta(mq^{9/4})$, and $d=\frac{1}{m(q+1)}$, so $\frac{q^2}{2M}=\Theta(q^{3/4}d)$, which is more than $111d$ because $q$ is large.

For the remaining pairs $i$ and $i+2$, one of $\mu_i\mu_{i+1}$ and $\mu_{i+1}\mu_{i+2}$ is at most $q+1$, and the other one is at most $(q+1)^{3/2}$. So, by \Cref{eq:gap}, they are at least $\frac{q-2}{q+1}+\frac{q-2}{(q+1)^{3/2}}$ apart, which is more than $1$ because $q$ is large. This also covers the two neighbors of the midpoint, which are at the same distance from it by symmetry.

\paragraph{Pairs of agents of the form $i$ and $j$ with $j\ge i+3$.} Every such pair is more than $1$ apart. Indeed, every two cells have a separator between them, so at most one of the triples $(i,i+1,i+2)$ and $(i+1,i+2,i+3)$ is a cell. The first and the last agent of the other triple are more than $1$ apart, and so are $i$ and $j$.

Altogether, two agents are within distance $1$ exactly when they are neighbors or the two agents on the outside of a settled cell, as claimed in the proof of \Cref{lem:graph}.